\documentclass[aps,reprint,longbibliography,superscriptaddress,nofootinbib,floatfix]{revtex4-2}
\usepackage[T1]{fontenc}
\usepackage{amsmath,amssymb,bm,graphicx}
\usepackage{placeins,needspace}
\usepackage{xcolor}
\definecolor{paperlink}{HTML}{155272}
\usepackage[unicode,colorlinks=true,linkcolor=paperlink,citecolor=paperlink,urlcolor=paperlink]{hyperref}
\hypersetup{pdfauthor={Xianglun Ma, Junyan Zhu, Tianhao Ren, Peihao Huang, Huixin Zhou, Qiuhao Chen, Feng Xiong},
  pdftitle={Scaling and Performance Limits of Distributed Surface Codes with Sparse Interconnects and Explicit Leakage}}
\newcommand{\us}{\ensuremath{\mu\mathrm{s}}}
\makeatletter
\def\frontmatter@abstractwidth{505pt}
\newenvironment{widefigurehere}{%
  \par\onecolumngrid
  \noindent\begin{minipage}{\textwidth}
  \centering\def\@captype{figure}%
}{%
  \end{minipage}\par\addvspace{12pt}
  \twocolumngrid
}
\newenvironment{tablehere}{%
  \par\addvspace{9pt}\noindent\begin{minipage}{\columnwidth}
  \centering\def\@captype{table}%
}{%
  \end{minipage}\par\addvspace{10pt}
}
\makeatother

\begin{document}
\title{Scaling and Performance Limits of Distributed Surface Codes\texorpdfstring{\\}{ }with Sparse Interconnects and Explicit Leakage}
\author{Xianglun Ma}
\affiliation{School of Physics, Xidian University, Xi'an, China}
\affiliation{Shenzhen International Quantum Academy, Shenzhen, China}
\author{Junyan Zhu}
\affiliation{School of Physics, Xidian University, Xi'an, China}
\author{Tianhao Ren}
\affiliation{School of Physics, Xidian University, Xi'an, China}
\author{Peihao Huang}
\email[Contact author: ]{huangpeihao@iqasz.cn}
\affiliation{Shenzhen International Quantum Academy, Shenzhen, China}
\author{Huixin Zhou}
\email[Contact author: ]{hxzhou@mail.xidian.edu.cn}
\affiliation{School of Physics, Xidian University, Xi'an, China}
\affiliation{Interdisciplinary Institute for Quantum Science and Technology, Xidian University, Xi'an, China}
\author{Qiuhao Chen}
\affiliation{Yangtze Delta Industrial Innovation Center of Quantum Science and Technology, Suzhou 215000, China}
\author{Feng Xiong}
\affiliation{Yangtze Delta Industrial Innovation Center of Quantum Science and Technology, Suzhou 215000, China}

\begin{abstract}
In a synchronous two-chip memory, even qubits far from the interface
accumulate idle errors while remote gates run. In simulations with
active leakage removal and 204-ns remote gates, increasing code distance
$D$ from 7 to 11 reduces both the remote gate fraction and logical
failure probability $P$. Yet for $60~\us$ of storage, the distributed-to-monolithic
failure ratio at equal distance rises from 1.66 to 2.94. The lifetime gain
$G_\tau$ over one module falls from 1.18 to 0.67.
At fixed timing and decoder priors, the slope of $\ln[-\ln(1-2P)]$ versus
the remote Pauli noise multiplier scales approximately as $m/(DL)$,
where $m$ counts remote gates per round and $L$ scales local noise.
One baseline per implementation and basis captures layout and waiting
costs. Across eight distance-11 implementations, the mean absolute
prediction error is 0.29 percentage points.
For a given decoder and link concurrency, we identify when only
the merged memory meets the error budget in both bases.
To our knowledge, this is the first circuit-level evaluation of sparse
interchip links in superconducting surface-code memories to explicitly
track leakage and its effects on remote gate partners.
\end{abstract}
\maketitle
\begin{widefigurehere}
\vspace{-18pt}
\includegraphics[width=.82\textwidth]{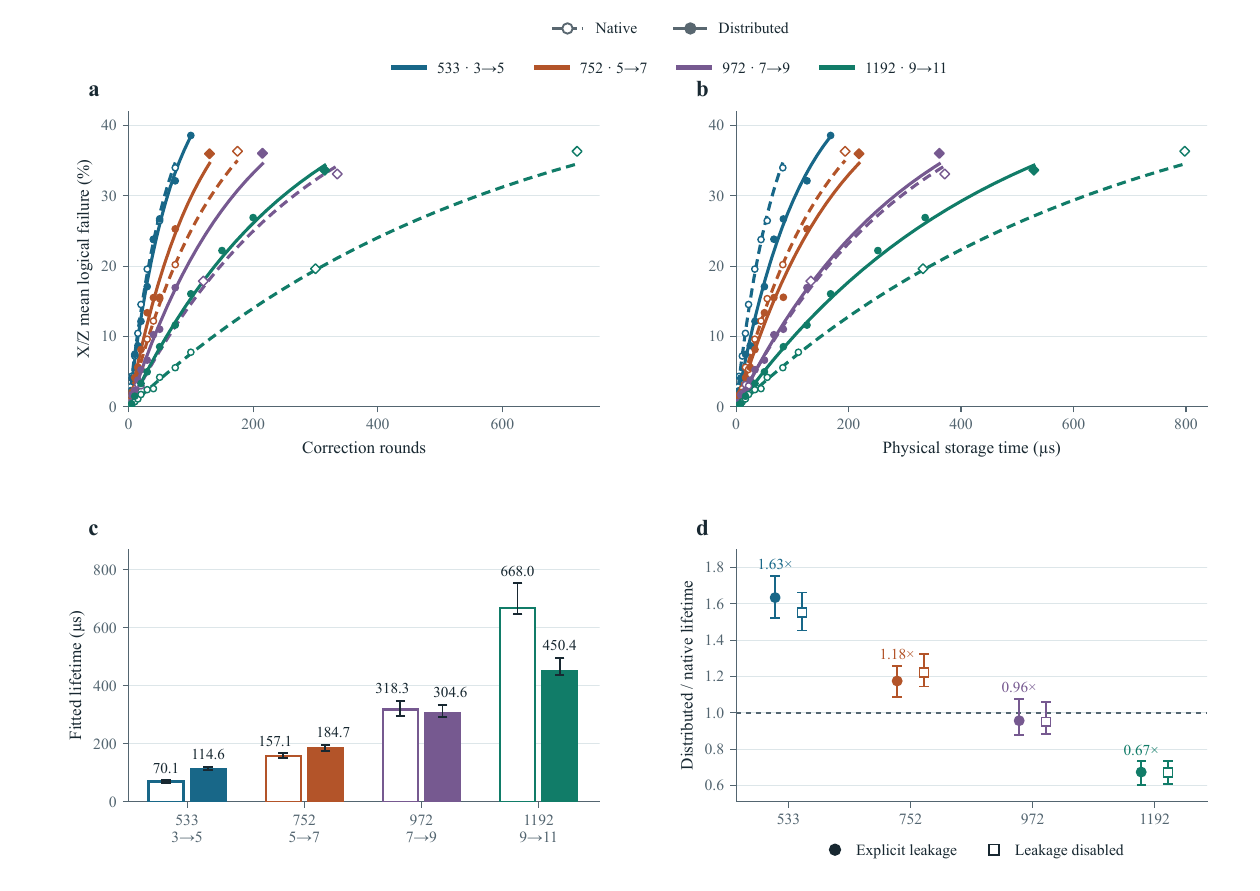}
\caption{Logical failure and lifetime of distributed and single-module (native)
memories. Labels give the target distance $D$, native distance $d$, and module count.
The three-module case 533 is shown for comparison with the two-module series
752, 972, and 1192. (a),(b) Mean cumulative failure in the $X$ and $Z$ bases versus
round count and storage time. Each point uses 1,024 trajectories per basis.
Curves show fits over the sampled ranges. Diamonds mark additional long runs.
(c) Fitted lifetime $\tau=-T/\ln(1-2\bar{\epsilon})$ for round duration $T$ and
basis-averaged fitted bulk error probability $\bar{\epsilon}$ per round.
(d) Lifetime gain $G_\tau=\tau_{\rm dist}/\tau_{\rm nat}$ with and without leakage. The dashed
line marks $G_\tau=1$. Panels (a)--(c) include leakage. Whiskers in (c),(d) show
pointwise 95\% bootstrap intervals. Data-qubit leakage removal is active.
Remote slots last 204~ns and the decoder-prior perturbation is $\sigma=0.19$.
OpenAI Codex assisted with the code for reproducing these plots.}
\label{fig:direct-memories}
\end{widefigurehere}

\section{Introduction}
\label{sec:introduction}

Two chips that each support a distance-7 surface code can
store two independent logical states or jointly protect one
state at distance 9. When is the extra distance worth giving
up the second memory? In our distance-9 circuit, only 26 of
288 data--check interactions per round cross the chip boundary.
Yet a qubit with no remote partner waits for remote gates
four times per round. A small set of gates thus sets the pace for the entire memory.

Below threshold, the probability of a logical error in a
surface code can fall exponentially with
distance~\cite{Dennis2002,Fowler2012,BravyiVargo2013}.
Superconducting chips support repeated error
correction~\cite{Krinner2022,Zhao2022} and error suppression
with increasing distance~\cite{Acharya2023,Google2025}.
One way to extend a code across chips is to measure checks
using shared entanglement~\cite{Nickerson2013,Nickerson2014,Li2016}.
Experiments have demonstrated interchip entanglement~\cite{Gold2021,Niu2023},
gate teleportation~\cite{Qiu2025}, and remote entangling
gates~\cite{Song2025}. We study direct gates between a check
ancilla on one chip and a data qubit on the other.

A narrow interface can tolerate higher error rates than the
bulk~\cite{Ramette2024}, yet waiting for a link exposes stored qubits
to decoherence~\cite{deBone2024,Singh2026}. Some architectures confine
this delay to the boundary~\cite{YuLiu2026}. We study circuits that
synchronize in every interaction layer. We track leakage explicitly
because a leaked qubit can disturb successive
partners~\cite{Ghosh2013,FowlerLeakage2013}. Active removal limits
these correlations~\cite{McEwen2021,Miao2023}, and a leakage report
can inform the decoder~\cite{Suchara2015,LocalClustering2025}.

A memory can fail more often per round and still last longer
[Fig.~\ref{fig:direct-memories}(a)--(c)]. Let $T$ denote the round
duration and $\bar\epsilon$ the fitted bulk error per round averaged
over the two bases. The lifetime and its gain over one constituent
(native) module are
\begin{equation*}
 \tau=-\frac{T}{\ln(1-2\bar\epsilon)},\qquad
 G_\tau=\frac{\tau_{\rm dist}}{\tau_{\rm nat}} .
\end{equation*}
Joining two distance-5 modules at distance 7 raises the
per-round error by 29\% and the round duration by 52\%.
The fitted lifetime increases by 17.5\%, from 157 to
$185~\us$ (Appendix~\ref{sec:lifetime}).
With 204-ns remote gates, $G_\tau$ for two modules falls from 1.18 at distance 7
to 0.96 at distance 9 and 0.67 at distance 11
[Fig.~\ref{fig:direct-memories}(d)]. The 95\% interval at distance 9
includes unity. The decline persists with leakage disabled.

At equal storage time, two references separate the cost of
distribution from the value of joining the chips.
A monolithic code of the same distance $D$ shows how well
the entire patch would perform on one chip.
A single module of distance $d=D-2$ is the alternative
available on either chip. At $D=11$ with 204-ns slots and $60~\us$ of storage, reducing
idle noise on data and check qubits alone moves the distributed
failure probability from 6.50\% to 3.19\%. It then beats one
module (4.40\%) but still trails the equal-distance code
(2.21\%). The gate noise and schedule are unchanged
(Sec.~\ref{sec:distance}).

Each layout has its own baseline failure probability, which
includes the cost of waiting. At fixed timing and decoder priors, we find
that the slope on a logarithmic error scale varies approximately
as $m/(DL)$, where $m$ counts remote gates per round and $L$
scales local noise. Combining a measured baseline with this
response to remote Pauli noise predicts a reversal in layout ranking. A layout with
56 remote gates outperforms one with 40 at low remote noise and falls
behind at higher noise
(Sec.~\ref{sec:response}).

The choice between one memory and two also depends on which
faults the decoder can correct. Despite strong detector activity
near the interface, adding interface leakage information to
location-aware matching changes fewer than 0.5\% of decisions
at two operating points (Sec.~\ref{sec:decoding}). We therefore
evaluate both memories with the intended decoder and test whether
the larger patch alone meets the required error budget in both
bases at the available concurrency (Sec.~\ref{sec:operating}).

\section{The growing relative penalty of sparse interconnects}
\label{sec:distance}

Two layouts use exactly 26 remote gates per round. Increasing the
target distance from 7 to 9 reduces the remote fraction from
15.48\% to 9.03\% and lowers the distributed failure probability
from 14.18\% to 9.05\%. Yet the failure ratio relative to a
monolithic memory of the same distance rises from 1.66 to 2.06.
At distance 11 the fraction is still close to 9\%, but the ratio
reaches 2.94. What makes a sparse interface increasingly costly
in relative terms?

\subsection{A smaller remote fraction and a larger penalty}
\label{sec:fractions}

\begin{figure*}[t]
\centering
\includegraphics[width=.985\textwidth]{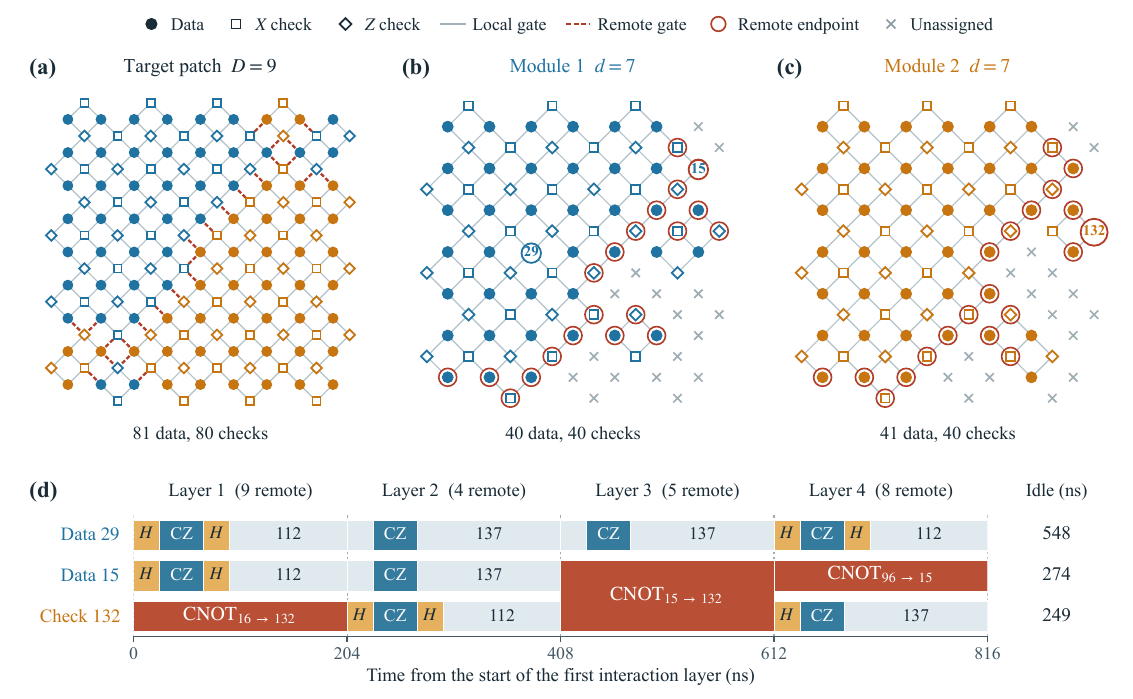}
\caption{From a distance-9 patch to the physical schedule of layout 972.
(a) Colors identify the two modules in target coordinates. Dashed edges
are the 26 remote interactions. (b),(c) The same qubits in the two
distance-7 coupling graphs. Rings mark endpoints of remote gates.
Crosses mark sites without a target data or check assignment. The numbered
sites are enlarged for identification. (d) Three physical timelines over
the four interaction layers. Counts above the layers refer to the entire
patch. Gray intervals are idle, with durations in ns printed for the
longer intervals. The shared block in layer 3 is one remote controlled-NOT
from data qubit 15 to check ancilla 132. Data qubit 29 undergoes four
local controlled-$Z$ gates and accumulates 548~ns of idle time.
The time origin is 25~ns after the start of the round.
OpenAI Codex assisted with the code that draws the layout and schedule.}
\label{fig:patch-clock}
\end{figure*}

The checks of a topological memory are local on the code
lattice~\cite{Kitaev2003,Dennis2002}. Which checks span chips
depends on physical placement~\cite{Wu2022,Lin2024}.
We partition a distance-$D$ rotated surface code~\cite{Horsman2012}
across two modules of native distance $d=D-2$, preserving all
stabilizer supports. Neither module alone can host the larger patch. An interaction between check $s$ and a data
qubit in its support $N(s)$ requires a remote controlled-NOT
(CNOT) when they occupy different modules
[Fig.~\ref{fig:patch-clock}(a)--(c)].

Let $\mu(v)$ denote the module assigned to a data qubit or check.
The number $m$ of remote gates per round and their fraction $f_{\rm r}$
of all data--check interactions are
\begin{equation}
 m=\sum_s\sum_{q\in N(s)}\mathbf{1}_{\mu(q)\ne\mu(s)},
 \qquad f_{\rm r}=\frac{m}{4D(D-1)} .
 \label{eq:remote-share}
\end{equation}
In layout 972,
26 gates involve 21 data qubits and 19 ancillas, with at most nine
gates running at once. The physical link count depends on how these
endpoints are connected.

\begin{table}[!htb]
\caption{Remote CNOTs per layer $m_\ell$ and per round $m$.
Peak concurrency $\max_\ell m_\ell$ gives the capacity required to
avoid queuing.}
\label{tab:resources}
\begin{ruledtabular}
\begin{tabular*}{\columnwidth}{@{\extracolsep{\fill}}lccccc}
Layout & $d\to D$ & $m$ & $f_{\rm r}$ & $(m_1,m_2,m_3,m_4)$ & Peak\\
\hline
752  & $5\to7$  & 26 & $15.48\%$ & $(5,12,5,4)$  & 12\\
972  & $7\to9$  & 26 & $9.03\%$  & $(9,4,5,8)$   & 9\\
1192 & $9\to11$ & 40 & $9.09\%$  & $(12,12,8,8)$ & 12\\
\end{tabular*}
\end{ruledtabular}
\end{table}

At $60~\us$, let $F_D$ and $M_D$ denote the distributed and
monolithic failure probabilities at the same distance. Unless
a basis is specified, we average over $X$ and $Z$ with equal
weights before forming ratios or logarithms. The baseline uses
16,384 independent trajectories per basis and memory, with
explicit leakage, data-qubit leakage removal (DQLR), and fixed
decoder priors (Appendix~\ref{sec:protocol}).

Table~\ref{tab:resources} gives two useful comparisons.
The first holds $m$ fixed while the patch grows.
The second increases $m$ from 26 to 40 at nearly constant
$f_{\rm r}$. The corresponding increases in $\rho_D=F_D/M_D$
are $0.394$ $[0.180,0.607]$ and $0.886$ $[0.484,1.288]$
[Fig.~\ref{fig:distance}(c)]. Both simultaneous 95\% intervals
exclude zero. The change in the ratio compares the two suppression factors
through the identity

\begin{equation}
 \frac{\rho_{D+2}}{\rho_D}
 =\frac{M_D/M_{D+2}}{F_D/F_{D+2}} .
 \label{eq:suppression}
\end{equation}
From 9 to 11, monolithic failure drops by 49.8\%, whereas distributed
failure drops by 28.2\%. This difference in suppression raises
$\rho_D$ by 43.1\% even though the change in absolute cost is
consistent with zero. The estimate is $-0.36$ percentage
points (pp), with an interval of $[-1.08,0.36]$~pp.

\subsection{How much of the distance gain survives?}
\label{sec:benchmarks}

\begin{figure*}[t]
\centering
\includegraphics[width=.985\textwidth]{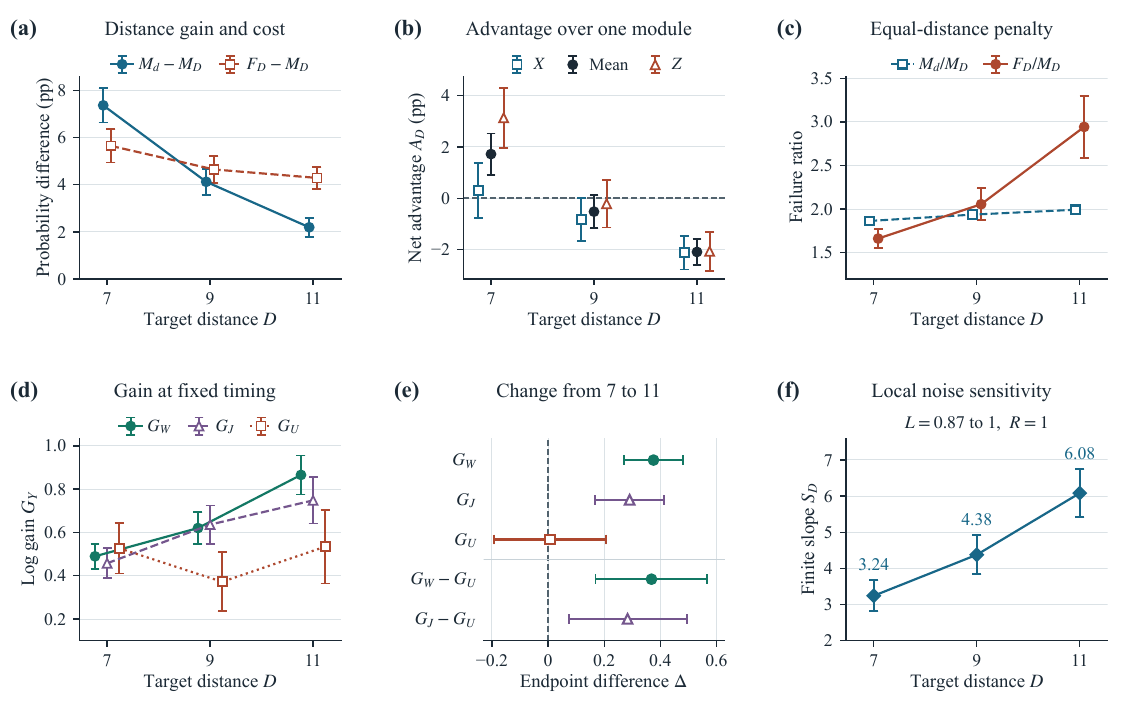}
\caption{Distance dependence of logical failure at $60~\us$.
(a) Distance gain and distribution cost. (b) Net advantage over one
module by basis and on average. (c) Failure ratio and the value at
parity with one module (dashed, point estimates).
(d) Log gains from reducing idle noise on all sites ($W$) or on data
and check qubits ($J$), and from setting $R=0$ ($U$).
(e) Endpoint changes in these gains and their differences.
(f) Sensitivity to local noise. Whiskers give simultaneous 95\%
intervals within each family. We bootstrap 23 mean and 12
basis comparisons in (a)--(c). For (d)--(f) we propagate binomial
uncertainties by the delta method with Bonferroni corrections over
9, 7, and 12 comparisons, respectively. Points are offset for clarity.
OpenAI Codex assisted with the plotting code.}
\label{fig:distance}
\end{figure*}

The practical comparison is with one of the two modules.
Let $M_d$ denote its failure probability at the same storage
time. At fixed basis or for the mean, the net advantage is

\begin{equation}
 A_D=M_d-F_D
 =\underbrace{(M_d-M_D)}_{\text{distance gain}}
 -\underbrace{(F_D-M_D)}_{\text{cost}} .
 \label{eq:advantage}
\end{equation}
The cost includes changes in round count, local operations, and waiting.
We estimate $A_D$ directly so that the common reference
$M_D$ cancels. Between $D=7$ and 11, the distance gain falls
from 7.37 to 2.19~pp. The cost falls by
only 1.36~pp, from 5.65 to 4.29~pp. The mean advantage thus
changes from $+1.72$ to $-2.10$~pp
[Fig.~\ref{fig:distance}(a),(b)].

A storage advantage requires positive simultaneous 95\% lower
bounds on $A_D$ in both bases. At $D=7$, only $Z$ meets this
condition. Despite the longer fitted lifetime of layout 752, the
$X$ advantage is $0.31$~pp $[-0.78,1.39]$. At $D=9$ neither
basis resolves the sign, and the mean is $-0.52$~pp
$[-1.16,0.11]$. At $D=11$, both bases favor one module, by
2.12~pp in $X$ and 2.07~pp in $Z$.

\subsection{Why sparse gates still impose waiting}
\label{sec:clock}

Gate duration affects memory errors through decoherence~\cite{TomitaSvore2014}.
Here remote gates set the duration of all four layers. For example, data qubit 29 in
Fig.~\ref{fig:patch-clock}(d) has only local interactions and
still waits 548~ns per round within these layers. With enough
capacity to avoid queuing and remote slots of length
$\tau_{\rm r}\ge92~\mathrm{ns}$, the round periods are

\begin{equation}
 T_{\rm mono}=1108~\mathrm{ns},\qquad
 T_{\rm dist}=865~\mathrm{ns}+4\tau_{\rm r}.
 \label{eq:round-duration}
\end{equation}
At $\tau_{\rm r}=204~\mathrm{ns}$ the distributed memory
completes 35 rounds in $60~\us$, followed by a data idle of
1165~ns. Both monolithic references complete 54 rounds with
168~ns left over.

Consider lengthening all four layers by $\Delta\tau_{\rm r}$ each
while keeping local operations fixed. Of the $4D^2$ data-qubit slots
in a round, $m$ contain a remote gate. The extra time in each remaining
slot is idle. The mean idle time per data qubit per round grows by
\begin{equation}
 \Delta\overline t_{\rm idle}
 =\left(4-\frac{m}{D^2}\right)\Delta\tau_{\rm r}.
 \label{eq:idle-exposure}
\end{equation}
An extra nanosecond per remote slot therefore adds 3.47, 3.68,
and 3.67~ns of waiting per data qubit at $D=7,9,11$. Since $m/D^2=4(1-1/D)f_{\rm r}$, this coefficient
approaches four as $f_{\rm r}\to0$ if remote gates still set the
duration of every layer. This limit applies to idle time alone.

Summing the actual idle intervals over the four layers gives
514, 534, and 527~ns per data qubit per round at $D=7,9,11$.
The mean wait even decreases slightly from 9 to 11. The growing
relative penalty therefore calls for a test of how strongly a
given change in idle noise affects logical failure.

\subsection{Waiting noise versus remote gate errors}
\label{sec:wait}

We hold the schedule fixed and vary one part of the noise model
at a time. The multiplier $L$ scales local errors for computational
inputs, including idle errors, readout errors, and new leakage. The remote multiplier $R$ scales
nonidentity Pauli errors on a remote CNOT when both inputs
are computational. The baseline has $L=R=1$.

\begin{table}[tb]
\caption{Mean failure probability (\%) at $60~\us$. The monolithic
references are $M_d$ and $M_D$. Variants of $F$ reduce idle noise
($W,J$), set $R=0$ ($U$), or set $L=0.87$ ($V$).
Each entry uses 16,384 trajectories per basis except $W$ and $V$
(32,768 each) and $U$ (4,096).}
\label{tab:distance}
\begin{ruledtabular}
\begin{tabular*}{\columnwidth}{@{\extracolsep{\fill}}cccccccc}
$D$ & $M_d$ & $M_D$ & $F$ & $W$ & $J$ & $U$ & $V$\\
\hline
7  & 15.90 & 8.53 & 14.18 & 9.24 & 9.52 & 8.94 & 9.56\\
9  &  8.53 & 4.40 &  9.05 & 5.09 & 5.02 & 6.43 & 5.15\\
11 &  4.40 & 2.21 &  6.50 & 2.85 & 3.19 & 3.92 & 2.90\\
\end{tabular*}
\end{ruledtabular}
\end{table}

In intervention $W$, we replace the noise channel of each idle
interval longer than 42~ns in the four layers by the channel for
42~ns of idling. For data qubit 29 in Fig.~\ref{fig:patch-clock}(d),
this changes two 112-ns and two 137-ns channels while leaving
both 25-ns idles intact. We apply this rule to all physical sites.
In $J$, we make the same substitution only on data qubits and ancillas assigned to
target checks. In $U$, we leave idles unchanged and set $R=0$.
This removes remote Pauli errors for two computational inputs while
retaining the response to leaked inputs. All three tests preserve
the 35 rounds, the residual idle, and the baseline decoder priors
(Table~\ref{tab:distance}).

To compare relative changes at different baseline probabilities,
consider the mean sign of the logical outcome, $1-2p$, assigning
$+1$ to success and $-1$ to failure. Its negative logarithm
$H(p)=-\ln(1-2p)$ approaches $2p$ for small $p$. We define
\begin{equation}
 g(p)=\ln H(p),\qquad G_Y(D)=g(F_D)-g(Y_D),
 \label{eq:gain}
\end{equation}
where $Y_D$ is the failure probability under intervention $Y$.
Thus $G_Y$ is a log ratio at one storage time and requires no
lifetime fit.

At $D=7$, reducing wait noise and removing remote Pauli errors
give similar gains. At $D=11$, $G_W$ reaches 0.866 while $G_U$
is 0.534 [Fig.~\ref{fig:distance}(d)]. Writing
$\Delta h=h(11)-h(7)$, we find $\Delta G_W=0.376$
$[0.272,0.480]$ and $\Delta G_U=0.007$ $[-0.193,0.207]$.
The small endpoint change in $G_U$ masks a dip to 0.372 at $D=9$.
The shared baseline cancels in the direct comparison
\begin{equation}
 \Delta(G_W-G_U)=\Delta[g(U_D)-g(W_D)] .
 \label{eq:direct-gains}
\end{equation}
It gives $0.369$ $[0.169,0.568]$. Restricting the substitution to
data and check qubits gives $\Delta(G_J-G_U)=0.283$
$[0.073,0.494]$ [Fig.~\ref{fig:distance}(e)].
These exploratory comparisons measure how the gains change with
distance. Remote errors remain consequential at $D=11$, where $U$
lowers failure from 6.50\% to 3.92\%.

How much of the distance dependence remains under $W$? On the
same logarithmic scale the gap to the equal-distance reference
grows by $\Delta[g(F_D)-g(M_D)]=0.547$ $[0.410,0.683]$.
Replacing $F_D$ by $W_D$ reduces this growth to $0.171$
$[0.035,0.307]$. Even with weaker idle noise, the distributed
memory still gains less from increasing distance.

\Needspace{7\baselineskip}
At $D=11$, $J$ brings failure to 3.19\%, between the two monolithic
references. Its advantage over one module is $0.67$~pp
$[0.07,1.28]$ in $X$ and $1.76$~pp $[1.07,2.45]$ in $Z$
(Bonferroni correction over 24 fixed-prior comparisons).
This reversal leaves the remote channel and clock unchanged.
Shortening the slots could also change the number of rounds and
the final idle.

\subsection{Sensitivity to local noise}
\label{sec:local-sensitivity}

Does a uniform reduction in local noise also help more at larger
distance? In an earlier scan at $R=1$, we interpolated $g(p)$ in
$\ln L$ between $L=0.75$ and 0.90. Matching the mean failure under
$W$ gave $L$ between 0.866 and 0.874. We drew fresh, independent
samples of $W$ and of a fourth intervention $V$ with $L=0.87$
and $R=1$. Relative to $F_D$, $V$ reduces mean failure
by 32.6\%, 43.2\%, and 55.4\% at $D=7,9,11$.

We quantify this sensitivity by the finite slope
\begin{equation}
 S_D=\frac{g(F_D)-g(V_D)}{\ln(1/0.87)} .
 \label{eq:local-slope}
\end{equation}
It increases from 3.24 to 6.08, a change of $2.84$ $[2.05,3.63]$
[Fig.~\ref{fig:distance}(f)]. The two interventions can agree closely
on average while affecting the bases differently. At $D=9$, $V_D-W_D$
is $+0.05$~pp on average, with point estimates of $-0.33$~pp in
$X$ and $+0.43$~pp in $Z$. Their $X$ minus $Z$ contrast is
$-0.76$~pp $[-1.34,-0.17]$ after correction over three distances.

A sparse interface can expose the whole patch to waiting, and
the relative benefit of reducing local noise grows across these
layouts. The interventions overlap, so their gains cannot be
added to apportion the penalty. With one layout per distance,
we cannot separate distance from placement. A further distinction is
visible in Fig.~\ref{fig:distance}(d). While $\rho_D$ grows at
both steps, the response $G_U$ to remote Pauli errors falls and
then rises. Which combination of gate count, distance, and local
noise sets this response?

\Needspace{10\baselineskip}
\section{An empirical scaling law for the response to remote gate noise}
\label{sec:response}

From distance 7 to 11 the ratio $\rho_D$ rises from 1.66 to
2.94, yet the log gain $G_U$ from removing remote Pauli errors
changes by $0.007$ $[-0.193,0.207]$ [Fig.~\ref{fig:distance}(d)]. The two
quantities answer different questions. The ratio compares
two memories. The gain measures how one memory responds when
the remote channel changes at a fixed clock rate. We seek a
rule for predicting this response from a single reference
measurement in each basis.

\subsection{Joint scans of local and remote noise}
\label{sec:joint-scan}

Let $P_{b,R}$ be the probability of logical failure in basis
$b$ at local noise multiplier $L$ and remote Pauli multiplier
$R$. We hold the storage time ($60~\us$), remote slot
(204~ns), and decoder priors fixed. For inputs in the computational
subspace, $L$ scales local errors, including idle noise and
new leakage. On the same inputs, $R$ scales the 15 nonidentity
Pauli weights of a remote gate. Their sum is $0.0113329\,R$.
The remote gate generates no new leakage in this sector.
At $R=0$ qubits still wait for the gate, and a leaked input
can still disturb its partner (Appendix~\ref{sec:trajectories}).

For each of 752, 972, and 1192 we sample 20 pairs $(L,R)$
per basis over $0.5\le L\le1.5$ and $0\le R\le2$.
Each of the six values of $L$ includes a reference at $R=1$.
At $D=11$, increasing $R$ from 0.5 to 1.5 raises mean
failure from 0.92\% to 1.95\% at $L=0.75$ and from 15.15\%
to 20.20\% at $L=1.25$. The absolute increase grows almost
fivefold, while the fractional increase falls from 113\% to
33\%. The same pattern holds at all three distances
(Table~\ref{tab:noise-scan}).

\begin{tablehere}
\caption{Response to increasing $R$ from 0.5 to 1.5.
For $\bar P_R=(P_{X,R}+P_{Z,R})/2$, we report the difference
$\bar P_{1.5}-\bar P_{0.5}$ in percentage points and the ratio
$\bar P_{1.5}/\bar P_{0.5}$. Each probability uses 4,096
trajectories per basis.}
\label{tab:noise-scan}
\begin{ruledtabular}
\begin{tabular*}{\columnwidth}{@{\extracolsep{\fill}}ccccc}
 & \multicolumn{2}{c}{Difference (pp)} & \multicolumn{2}{c}{Ratio}\\
\cline{2-3}\cline{4-5}
$D$ & $L=0.75$ & $L=1.25$ & $L=0.75$ & $L=1.25$\\
\hline
7  & 3.32 & 6.09 & 1.80 & 1.27\\
9  & 1.32 & 3.60 & 1.65 & 1.19\\
11 & 1.04 & 5.05 & 2.13 & 1.33\\
\end{tabular*}
\end{ruledtabular}
\end{tablehere}

\subsection{Scaling of the logarithmic response}
\label{sec:calibration}

\begin{figure*}[t]
\centering
\includegraphics[width=.985\textwidth]{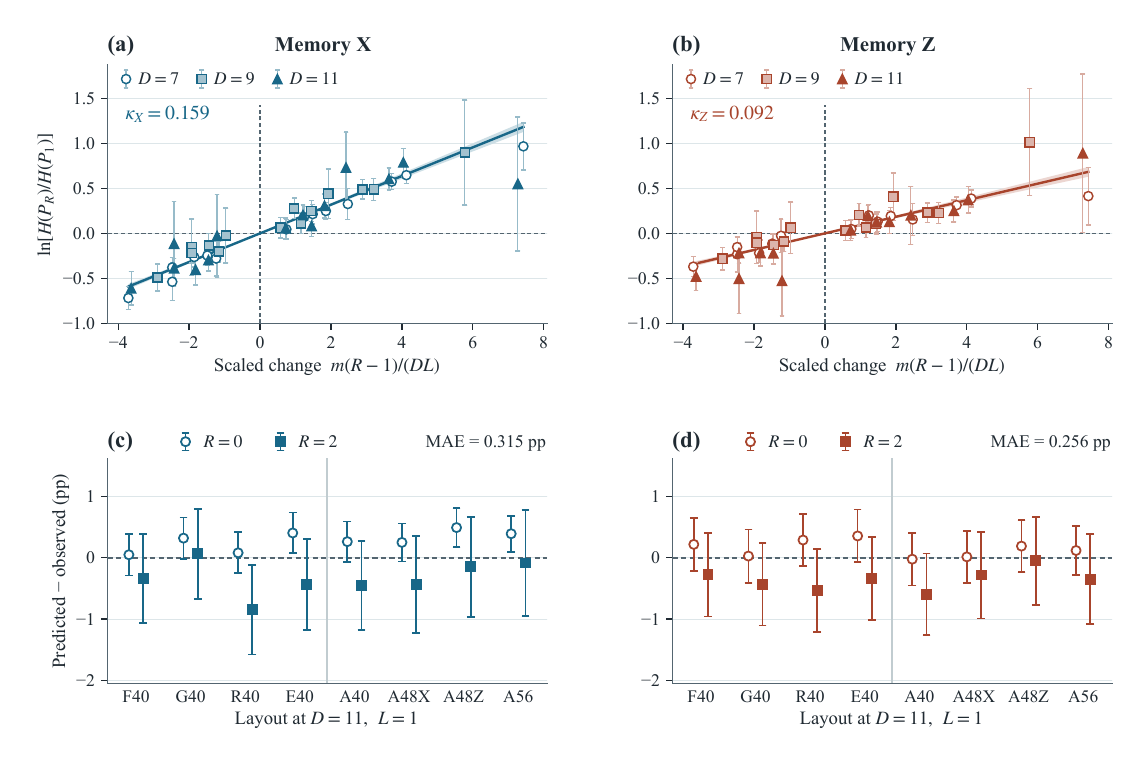}
\caption{Response to remote Pauli noise at $60~\us$ with 204-ns slots.
(a),(b) For each basis, $P_R$ denotes failure at multiplier $R$.
Each point compares a setting to $R=1$ at the same $D$ and $L$.
Lines show the joint binomial fit to 120 settings. Shading gives
pointwise 95\% intervals from the slope uncertainty.
(c),(d) Prediction errors for eight distance-11 implementations.
We use the fitted slopes and one measured $R=1$ reference for each
implementation and basis. MAE is the
mean absolute error in percentage points. Whiskers show pointwise
95\% delta-method intervals. In (c),(d) they include sampling error
at the reference and test points with slopes held fixed.
OpenAI Codex assisted with the code for plotting the fits and predictions.}
\label{fig:response}
\end{figure*}

To compare changes at different starting probabilities, we
use $H(p)=-\ln(1-2p)$ and $g(p)=\ln H(p)$ from
Eq.~\eqref{eq:gain}. For small $p$, a difference in $g$ is
approximately the logarithm of the failure ratio. We use
the full transformation and take a finite difference in
each basis,
\begin{equation}
 \chi_b(R_1,R_2)=
 \frac{g(P_{b,R_2})-g(P_{b,R_1})}{R_2-R_1},
 \quad R_2\ne R_1 .
 \label{eq:chi}
\end{equation}
Over the sampled range, the data support the empirical relation
\begin{equation}
 \boxed{\displaystyle
  \chi_b(R_1,R_2)\simeq\kappa_b\,\frac{m}{DL} .}
 \label{eq:remote-response}
\end{equation}
Here $m$ counts remote operations per round. The number
of operations that can run concurrently enters the schedule
separately (Sec.~\ref{sec:capacity}). Subtracting $g(P_{b,1})$
removes the intercept for each implementation and local
noise level. The remaining change should fall on a common
line of slope $\kappa_b$ against $m(R-1)/(DL)$
[Fig.~\ref{fig:response}(a),(b)].

We estimate the slopes by binomial maximum likelihood from
all 120 counts (614,400 trajectories). The fit has one
intercept per $(D,b,L)$ and one coefficient per basis, for
38 parameters. Fitting the counts uses each reference once,
even when it contributes to several of the 84 plotted
differences. The estimates and pointwise 95\% intervals
from the Fisher information are
\begin{align}
 \kappa_X &= 0.1591 \quad [0.1516,0.1666],\nonumber\\
 \kappa_Z &= 0.0919 \quad [0.0846,0.0993].
 \label{eq:kappas}
\end{align}
Thus $X$ is about 1.73 times as sensitive as $Z$ on this
scale. The residual deviance is 80.1 on 82 degrees of freedom.
Replacing $m/(DL)$ by $m/L$ or $f_{\rm r}/L$ raises the
deviance to 138.9 or 204.8, respectively. Omitting $1/L$
gives 199.9. The alternative $m/[(D-1)L]$ fits nearly as
well as $m/(DL)$, with a deviance of 85.3.

To test prediction at a distance omitted from calibration,
we fit the two coefficients at $L=1$ using the other two
distances. At the omitted distance we supply a measured
$R=1$ reference for each $(b,L)$. Across 84 predictions,
the mean absolute error (MAE) is 0.544~pp for $m/(DL)$,
0.587~pp for $m/[(D-1)L]$, and 1.160~pp for $f_{\rm r}/L$
(Table~\ref{tab:validation}). Using $m/D$ in place of the remote
fraction more than halves the MAE. The difference between
$m/D$ and $m/(D-1)$ is much smaller.

\subsection{Why a falling remote fraction can leave a finite response}
\label{sec:dilution}

From $D=7$ to 11,
$f_{\rm r}$ falls by 41\%, whereas $m/D$ changes from
$26/7$ to $40/11$, a decrease of only 2\%. At $D=9$,
$m/D=26/9$ is smaller than either value. This dip also
appears in $G_U$, which uses the basis-averaged probability.

A simple expansion illustrates how these trends can coexist.
Motivated by exponential error suppression below
threshold~\cite{BravyiVargo2013}, suppose locally that
$H(P_{b,R})$ is proportional to $[(1-w)L+wR]^n$,
where $w$ is an effective remote noise weight and $n$
is an effective exponent. At fixed $L>0$ and bounded $R$,
expansion in small $w$ gives
\begin{equation}
 \ln\frac{H(P_{b,R})}{H(P_{b,1})}
 = n w\,\frac{R-1}{L}+O(nw^2).
 \label{eq:weight}
\end{equation}
If $w$ tracks $f_{\rm r}$ and $n$ grows linearly with
distance, then $nw$ scales as $D f_{\rm r}=m/[4(D-1)]$.
For an interface with $m$ proportional to $D$, an
$O(1/D)$ weight can therefore produce an $O(1)$ response.
In this example, replacing $m/(D-1)$ by $m/D$ changes the
prediction at the same order as the neglected terms.

This argument gives a possible mechanism. The scan does
not establish either assumption. Fitting the more general
scale $mD^{-\alpha}L^{-\gamma}$ gives $\alpha=0.84$
$[0.62,1.05]$ and $\gamma=0.97$ $[0.81,1.14]$.
Both intervals include unity. Three distances leave the
asymptotic exponents undetermined.

\subsection{Does the gate count improve prediction across layouts?}
\label{sec:prediction}

We next fix $D=11$ and $L=1$ and vary the implementation.
This comparison tests the count dependence at one $(D,L)$.
It cannot identify the exponents of $D$ and $L$. Given a
measured reference $\widehat P_{b,1}$ and
$x=m(R-1)/(DL)$, Eq.~\eqref{eq:remote-response} gives
\begin{equation}
 \widehat P_{b,R}=\frac{1-(1-2\widehat P_{b,1})^{a_b}}{2},
 \qquad a_b=e^{\kappa_b x}.
 \label{eq:predict}
\end{equation}
The reference incorporates placement, waiting, and local
faults. Gate count enters the change from that reference.
We predict each basis separately before averaging.

\begin{figure*}[t]
\centering
\includegraphics[width=.985\textwidth]{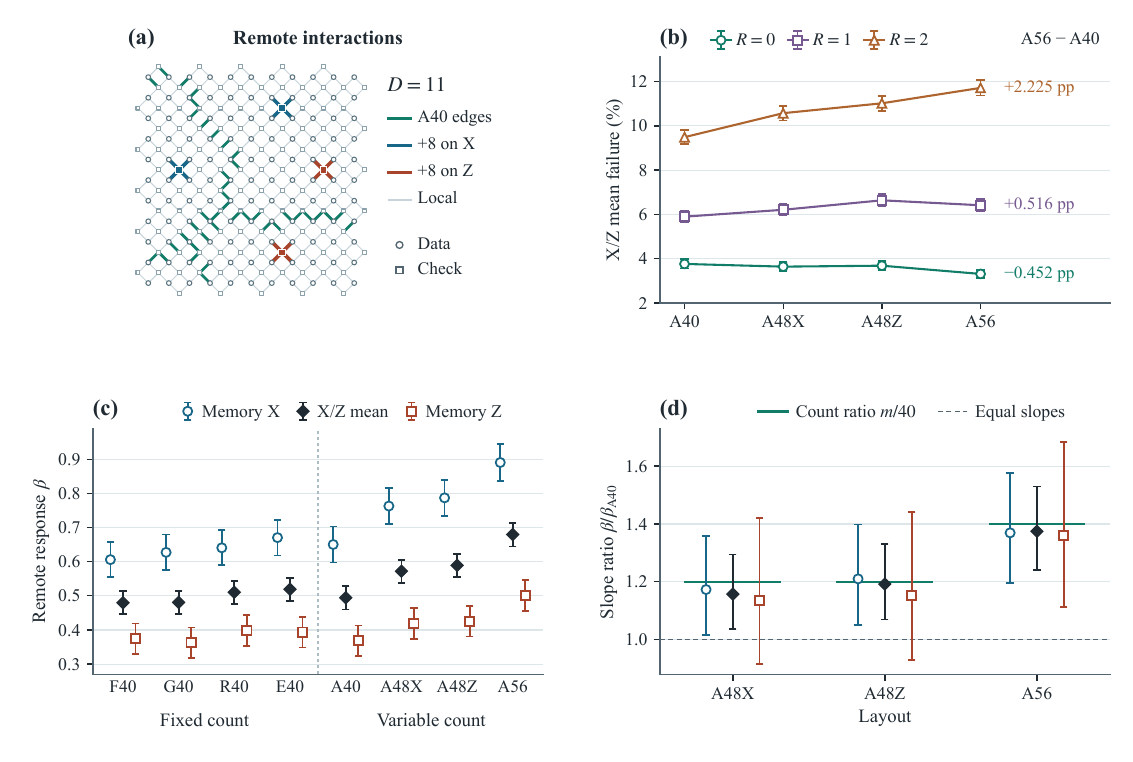}
\caption{Remote gate count and layout ranking at $D=11$, $L=1$.
(a) Remote interactions shared by the A series and the eight additional
interactions on each check type. (b) Mean failure at $60~\us$ and
differences between A56 and A40 in the main scan. Each setting uses
16,384 trajectories per basis. (c) Endpoint slopes for the four
fixed-count controls and the A series. Diamonds use the mean probability
before transformation. (d) Slopes relative to A40. Green lines mark
the gate count ratios. Whiskers give pointwise 95\% intervals in
(b),(c) and simultaneous 95\% Fieller intervals in (d), with separate
Bonferroni corrections for three mean and six basis-specific ratios.
OpenAI Codex assisted with the code for drawing the layouts and plotting the data.}
\label{fig:layouts}
\end{figure*}

\Needspace{5\baselineskip}
At $D=11$ and $L=1$, F40, G40, R40, and E40 vary the placement
of $(12,12,8,8)$ remote gates across four layers. R40 resamples
1192 independently. A40 shares the placement of R40 but
uses nine spare DQLR partners instead of one. Keeping the DQLR
pairings of A40, we move two $X$ checks (A48X) or two $Z$ checks
(A48Z) across modules. Each move of a check converts four local
interactions into remote ones. A56 combines both changes and keeps
the original 40 remote interactions [Fig.~\ref{fig:layouts}(a)].

Using Eq.~\eqref{eq:kappas} without refitting, we predict
$R=0$ and 2 for each implementation and basis. The 32
predictions share 16 measured references. Their MAE is
0.285~pp (0.315 in $X$, 0.256 in $Z$), compared with
3.242~pp if we simply retain each reference probability
[Fig.~\ref{fig:response}(c),(d)].

How much of this improvement comes from using the actual
gate count? In a post hoc comparison we keep the same
references and coefficients and set $m=40$ in
Eq.~\eqref{eq:predict} for every implementation. The MAE
rises to 0.581~pp. Only A48X, A48Z, and A56 distinguish
the predictions. For these three implementations the
MAE falls from 1.021 to 0.233~pp when we use the actual
counts. All 12 absolute errors decrease. The 12 predictions
share six references, one per implementation and basis.

The fixed count underestimates how far apart the endpoints
are. Across the six pairs the measured increase in failure
from $R=0$ to 2 averages 7.55~pp. The fixed count predicts
5.51~pp and the actual counts predict 7.09~pp. The predicted
span is still too small in each pair. Fitting the slopes solely to
the five 40-gate implementations also favors the actual counts
(0.293 versus 0.689~pp MAE on the same 12 endpoints).

Across all eight implementations, predictions exceed observations by
0.214~pp on average at $R=0$ and fall short by 0.346~pp
at $R=2$. The coefficients thus transfer only approximately
(Appendix~\ref{sec:count-check}).

We can also test the gate-count ratios using the endpoints
alone, without the reference measurements or the fitted
coefficients. At fixed $D$ and $L$, Eq.~\eqref{eq:remote-response}
predicts
\begin{equation}
 \beta_b=\chi_b(0,2),\qquad
 \frac{\beta_b}{\beta_b(\mathrm{A40})}\simeq\frac{m}{40} .
 \label{eq:remote-secant}
\end{equation}
All eight implementations have a larger estimated slope in $X$
than in $Z$ [Fig.~\ref{fig:layouts}(c)]. Increasing $m$ from 40 to
56 predicts a factor of 1.4 in each basis. The measured ratios to
A40 are 1.369 in $X$ and 1.361 in $Z$. All six basis-specific
intervals in Fig.~\ref{fig:layouts}(d) include their predicted
ratios.

For comparison with Sec.~\ref{sec:distance}, we also take the
secant after averaging the probabilities. This statistic is
distinct from the mean of the two slopes because $g$ is nonlinear.
It ranges from 0.480 to 0.519 across the four fixed-count controls.
Relative to A40 the ratios are 1.157, 1.192, and 1.375 for
A48X, A48Z, and A56. The simultaneous interval for A56 is
$[1.240,1.529]$.

\subsection{Layout reversal and the remote error budget}
\label{sec:ranking}

The steeper slope of A56 means that it gains more than A40
when $R$ falls and loses more when $R$ rises. For the difference in
mean failure (A56 minus A40), Eq.~\eqref{eq:predict} gives $-0.317$~pp at $R=0$ and $+2.531$~pp
at $R=2$ using only the nominal measurements and
Eq.~\eqref{eq:kappas}.

The ordering does reverse [Fig.~\ref{fig:layouts}(b)].
A56 has lower mean failure at $R=0$ (3.31\% versus 3.77\%)
and higher failure at $R=2$ (11.71\% versus 9.49\%).
The differences are $-0.452$~pp $[-0.797,-0.106]$ and
$+2.225$~pp $[1.650,2.800]$ (simultaneous 95\% intervals
over the three main-scan comparisons). At $R=1$ the
difference is $+0.516$~pp in the main scan and $+0.250$~pp
$[-0.169,0.670]$ in an independent repeat excluded from
prediction (two comparisons). The crossing remains
imprecise.

Moving checks changes local gates, idles, and peak demand.
In the A series the peak is $m/4+2$ and rises from 12 to
16. Gate count improves prediction in this series, but the
data cannot separate its effect from that of peak demand
(Appendix~\ref{sec:robustness}).

\Needspace{7\baselineskip}
How quiet must the remote gates be for the larger patch to beat
one module? Let $M_{d,b}$ denote failure on that module in basis $b$
at the same $L$. Since $g$ is increasing, the fitted response in
Eq.~\eqref{eq:remote-response} favors the distributed memory in
both bases when
\begin{equation}
 R < \min_{b\in\{X,Z\}}\left\{
 1+\frac{DL}{\kappa_b m}
 \ln\frac{H(M_{d,b})}{H(P_{b,1})}\right\}.
 \label{eq:remote-margin}
\end{equation}
The logarithm measures the margin at the reference point.
A small slope helps preserve a positive margin but also limits
how much reducing $R$ can recover from a deficit.

We compare the A series with the distance-9 module of
Sec.~\ref{sec:benchmarks}. For A56 the two terms inside the
minimum are 0.31 in $X$ and 0.42 in $Z$. These interpolations
suggest where to sample more finely. We assess advantage directly
at the simulated points using Wilson
score bounds to construct difference intervals with a Bonferroni
correction over 24 exploratory comparisons (four layouts, three settings,
two bases).

At $R=0$, only A56, the most sensitive layout, has a resolved
advantage over one module in both bases. It gains $1.18$~pp $[0.60,1.76]$ in
$X$ and $1.00$~pp $[0.28,1.72]$ in $Z$. The other three $Z$
intervals include zero. At $R=1$ and 2, all four layouts lose
to the module in both bases.

This comparison with a module differs from comparing A56
directly with A40. For example, at $R=0$ the $Z$ difference
between A56 and A40 is $-0.482$~pp $[-0.993,0.028]$ after
correction for the two bases. The resolved reversal in the
mean does not establish an advantage in each basis.

The measured reference sets the margin over a single module.
The fitted slope translates it into an estimated range of
remote error rates at fixed timing and decoder priors. A layout with more remote gates
can therefore win at low $R$ and lose as the interface degrades.
The present scan resolves this reversal but leaves its precise
location and the boundary of two-basis advantage undetermined.

\section{Why do interface hotspots yield only modest decoding gains?}
\label{sec:decoding}

Can a decoder exploit the spatial pattern of remote noise? We first locate
the excess detector activity. We then hold each noisy record
fixed and ask when additional readout information changes
the inferred logical bit.

\subsection{Where remote noise changes the syndrome}
\label{sec:hotspots}

At each data qubit we measure how often at least one adjacent
check changes between successive rounds. We
subtract the probability obtained with ideal, sector-preserving
remote gates at the same scheduled times. This control also
changes the action on leaked inputs, which the $R=0$ control
in Sec.~\ref{sec:response} retains.

\begin{figure*}[t]
\centering
\includegraphics[width=.93\textwidth]{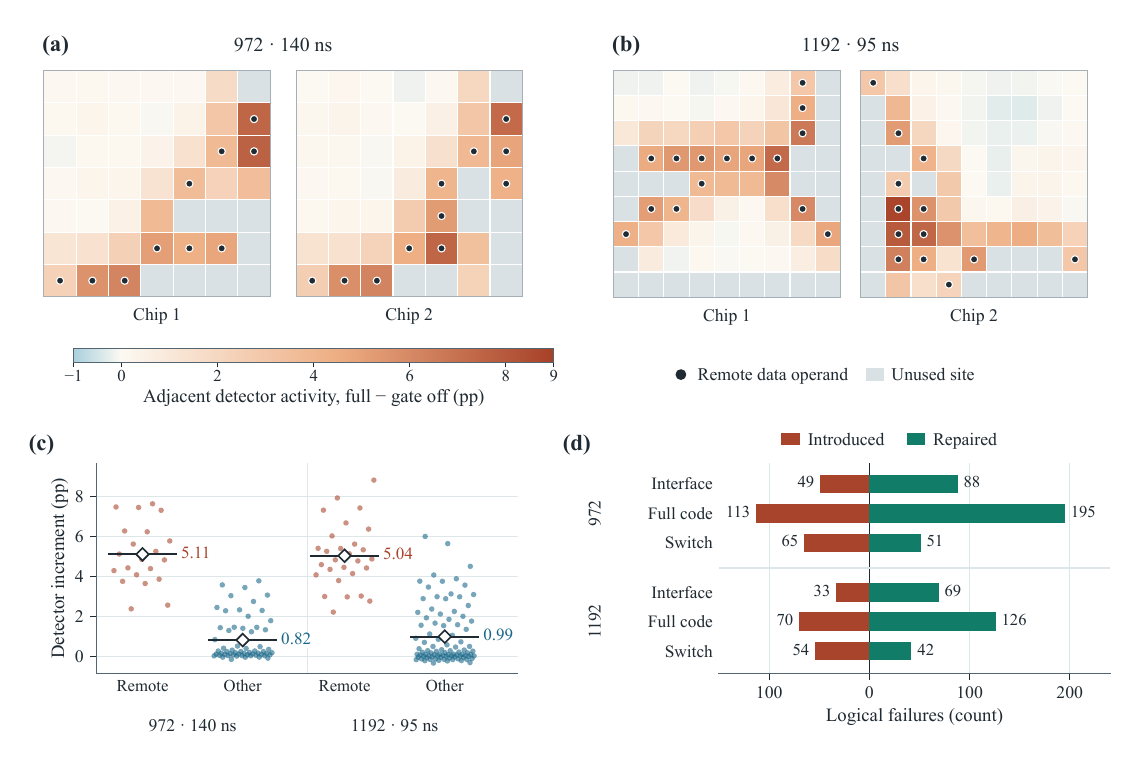}
\caption{Spatial response to remote noise and changes in logical
decisions. (a),(b) Increase in the probability that at least one
adjacent detector fires when the ideal remote gates are replaced by
the full channel at the same times. We average over four
interior slices of a five-round circuit and both bases, with
32,768 trajectories per condition and basis. Dots mark remote data
operands. (c) Site increments and their group means (diamonds).
(d) Separate $60$-\us{} tests on 32,768 records per layout.
Bars count failures introduced (left) and repaired (right).
Interface and full-code propagation are compared with binary matching.
The switch selects interface propagation if an interface flag is
present and full-code propagation otherwise. We compare it with
using full-code propagation on every record.
OpenAI Codex assisted with the code for the maps and plots.}
\label{fig:hotspots}
\end{figure*}

At 204~ns, the mean increase on data qubits participating in
remote gates is 4.77~pp for 972 and 4.86~pp for 1192. On the
remaining data qubits it is only 0.69 and 0.92~pp, respectively.
The pattern persists at the shorter slots used for the decoder
tests [Fig.~\ref{fig:hotspots}(a)--(c)]. For 972 at 140~ns the
21 remote data operands average 5.11~pp and the other 60 sites
average 0.82~pp. For 1192 at 95~ns the corresponding means
are 5.04~pp on 28 sites and 0.99~pp on 93 sites.

A single check can contribute to several neighboring sites.
The hotspot locates a change in the distribution of syndromes.
It does not identify the fault on an individual run or determine
which logical correction that run needs.

\begin{figure*}[t]
\centering
\includegraphics[width=.97\textwidth]{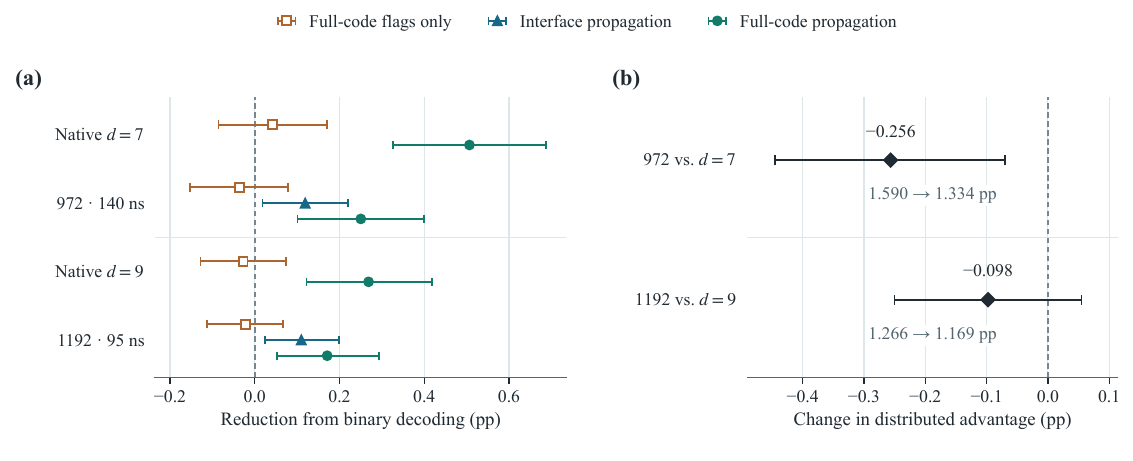}
\caption{Leakage-aware decoding at $60~\us$ with active DQLR.
(a) Reduction in mean logical failure relative to binary correlated
matching. Flags alone modify readout uncertainty. Propagation also
uses the scheduled contacts preceding a flag in the indicated region.
(b) Change in native minus distributed failure when both
use full-code propagation. Arrows give the advantage before and after
the change. Each memory uses 16,384 trajectories per basis. Whiskers
are simultaneous 95\% paired bootstrap intervals stratified by basis
and batch, with separate corrections for ten comparisons in (a) and
two in (b).
OpenAI Codex assisted with the plotting code.}
\label{fig:decoder}
\end{figure*}

Do checks with more remote contacts also report more leakage?
At 204~ns, 12 checks differ by one contact between F40 and
G40, and 16 between E40 and R40. At each check we subtract
the rate with fewer remote contacts from the rate with more,
then average over checks and bases.
As $R$ rises from 0 to 2, the difference in check flip rates
goes from $-0.78$ to $+1.27$~pp for F40/G40 and from $-0.60$
to $+0.87$~pp for E40/R40. The level-2 report differences
remain near $-0.019$~pp in both pairs. In the model, the remote Pauli
faults scaled by $R$ can flip checks without causing leakage.

\subsection{When do interface flags help?}
\label{sec:interface-decisions}

For 972 at 140~ns and 1192 at 95~ns we decode the same $60$-\us{} records
with and without level-2 readout flags. The binary baseline already uses the circuit schedule and
location-dependent error probabilities.
The interface decoder uses flags on remote data operands, their
neighboring checks, and remote check operands. For a flagged
check it also considers data errors propagated through the
gates preceding the report (Appendix~\ref{sec:decoder-inference}).
Extending the same rule to all checks and data qubits gives
our full-code decoder. No decoder sees the internal leakage
trajectory or the ensemble map in Fig.~\ref{fig:hotspots}.

Let $\mathcal F$ denote at least one eligible flag and
$C$ a change in the predicted logical bit relative to binary
matching. Without a flag the decoder retains the binary decision. On a disagreement exactly one decision is correct.
If $u$ is the probability that the new decision is correct
given $C$, the reduction in failure probability relative to the binary baseline is
\begin{equation}
 r_{\rm dec}=\Pr(\mathcal F)\Pr(C\mid\mathcal F)(2u-1).
 \label{eq:decision}
\end{equation}
For $N_C$ disagreements on $N$ paired records, the first two
factors give $N_C/N$. Of the changed decisions a fraction
$u$ correct binary errors and a fraction $1-u$ introduce
errors. Even a flag that favors the correct decision on
disagreements can yield little net gain if the decoders
agree on almost all records. For the interface decoder, $N_C/N$ is
only 0.418\% for 972 and 0.311\% for 1192. Among those
changes the interface decoder is correct 64.2\% and 67.6\%
of the time, respectively.

\begin{table}[!htb]\centering
\caption{Changes from binary matching on 32,768 paired records per
row. Both variants use propagation. Columns give flag coverage, the fraction of
flagged records with a new decision, the number $N_C$ of changes,
and the fraction $u$ of changes that repair a failure.}
\label{tab:decisions}
\begin{ruledtabular}
\begin{tabular*}{\columnwidth}{@{\extracolsep{\fill}}llrrrr}
Scope & Memory & $\Pr(\mathcal F)$ & $\Pr(C\mid\mathcal F)$ & $N_C$ & $u$\\
\hline
Interface & 972  & 57.06\% & 0.733\% & 137 & 64.2\%\\
          & 1192 & 74.95\% & 0.415\% & 102 & 67.6\%\\
\hline
Full code & $d=7$ & 83.21\% & 1.621\% & 442 & 68.8\%\\
          & 972   & 88.72\% & 1.059\% & 308 & 63.3\%\\
          & $d=9$ & 95.28\% & 0.955\% & 298 & 64.8\%\\
          & 1192  & 97.82\% & 0.611\% & 196 & 64.3\%\\
\end{tabular*}
\end{ruledtabular}
\end{table}

Interface flags occur on 18,699 of 32,768 records for 972,
yet only 137 decisions change (Table~\ref{tab:decisions}).
Of these, 88 repair failures and 49 introduce new ones
[Fig.~\ref{fig:hotspots}(d)]. For 1192, 24,561 records
carry flags but only 102 decisions change, with 69 repairs
and 33 new failures. The net reductions are
$0.119$~pp $[0.018,0.220]$ and
$0.110$~pp $[0.024,0.198]$, respectively
[Fig.~\ref{fig:decoder}(a)]. Both gains are resolved.
In either layout, fewer than 1\% of flagged records lead to
a different logical decision.

Does matching a flag to its actual contacts help? We permute propagation
templates among interface checks in the same round, keeping
the reports, locations, weights, and syndrome fixed. On
8,192 records per basis and layout, restoring the correct
assignment repairs 77 failures and introduces 49 across the
four strata (pooled two-sided exact McNemar $p=0.016$).
Matching the locations therefore helps on this control.

\Needspace{5\baselineskip}
Can the flag also tell us when to prefer the interface decoder?
On the main test records, the interface decoder succeeds
where full-code propagation fails on 80 runs for 972 and
48 for 1192. The reverse occurs on 123 and 68 runs.
Selecting the interface output whenever an interface flag
appears adds a net 14 and 12 failures relative to always
using the full code [Fig.~\ref{fig:hotspots}(d)]. On the
flagged records the switch repairs 51 and 42 failures but
introduces 65 and 54. The flag alone does not reliably
select the better decision in these samples.

\subsection{Why the native module can gain more}
\label{sec:decoder-advantage}

Leakage has a measurable physical cost at both operating
points. In a separate on/off comparison at $60~\us$,
enabling leakage raises mean failure by 2.35~pp
$[2.09,2.60]$ for 972 and 1.24~pp $[1.07,1.41]$ for
1192 (pointwise 95\% intervals). A readout flag reveals
only part of this history.

Using flags throughout the code to account for readout
uncertainty alone gives intervals containing zero in all
four memories. Adding scheduled propagation yields a
resolved reduction relative to binary matching in all four
[Fig.~\ref{fig:decoder}(a)]. Both native modules show larger
absolute reductions in the point estimates. For $d=7$ and 972 they are
0.507 and 0.250~pp. For $d=9$ and 1192 they are 0.269
and 0.171~pp.

The second pair illustrates the role of $N_C$. Full-code flags are more
frequent on 1192, yet they change only 196 decisions,
compared with 298 on the native patch. The fractions
of changes that correct a failure are nearly identical
(64.3\% and 64.8\%). In the first pair the native patch
has both more changes and a higher repair fraction
(Table~\ref{tab:decisions}).

When both memories adopt the same decoding rule, the
change in the mean advantage of Eq.~\eqref{eq:advantage} is
\begin{equation}
 \Delta A_D=A_D^{\rm full}-A_D^{\rm binary}
 =r_{\rm dist}-r_{\rm native}.
 \label{eq:decoder-advantage}
\end{equation}
For 972 the mean advantage narrows from 1.590 to 1.334~pp,
a change of $-0.256$~pp $[-0.446,-0.070]$. For 1192
it narrows from 1.266 to 1.169~pp, a change of
$-0.098$~pp $[-0.250,0.055]$
[Fig.~\ref{fig:decoder}(b)]. Only the first change is
resolved. These comparisons concern the mean over bases.
They do not establish an advantage in each basis.

A hotspot is an average over many runs. A decoder must
distinguish the two logical alternatives on a single run.
Here the extra flags rarely change that choice, and some
changes undo correct decisions. The measured gains apply
to these matching rules. Decoders that exploit additional
circuit correlations~\cite{Higgott2023} or learn from syndrome
histories~\cite{Bausch2024} may use the same records differently.

\section{Operating conditions for distributed quantum memory advantage}
\label{sec:operating}

Two chips can store two logical qubits separately or protect
one at a larger distance. When does the extra protection
justify giving up the second memory? We first test whether
joining the chips reduces failure in both bases. We then ask
whether it enables a particular storage task that a single
module cannot perform to specification.

For a given local noise level, measure $M_{d,b}$ on one
module using the intended decoder and storage time. Let
$F_{D,b}$ be the corresponding distributed failure probability.
Our measure of the margin over one module is
\begin{equation}
 B=\min_{b\in\{X,Z\}}\operatorname{LCB}(M_{d,b}-F_{D,b}),
 \label{eq:operating-margin}
\end{equation}
where LCB denotes the lower end of a simultaneous 95\%
interval. Positive $B$ establishes an improvement in both
bases. If $B\leq0$, the data may still be inconclusive.
The comparisons below use $60~\us$, the reference local noise
($L=1$), explicit leakage, and active DQLR. At another $L$,
both the native reference and the distributed operating point
must be reevaluated.

\subsection{Remote fidelity and gate duration}
\label{sec:hardware-grid}

For networked checks, the rate and fidelity of entanglement
generation matter~\cite{Jacinto2026,Marqversen2026}. The waiting
time depends on whether modules fuse Bell pairs~\cite{Singh2026}
or use single-shot emission~\cite{SingleShotGHZ2026}.
For direct gates we scan duration and Pauli noise.

With two computational inputs the remote Pauli channel has
nonidentity weight $p_0 R$, with $p_0=0.0113329$. Its average
two-qubit gate fidelity is
\begin{equation}
 \mathcal F_{\rm avg}^{\mathsf{CC}}(R)=1-\tfrac45 p_0 R .
 \label{eq:fidelity}
\end{equation}
At $R=1$ this gives 99.093\%. This fidelity characterizes
the normalized computational channel. It excludes the action
on leaked inputs and differs from the experimental
cross-entropy benchmark~\cite{Song2025}.

\begin{figure*}[t]
\centering
\includegraphics[width=.965\textwidth]{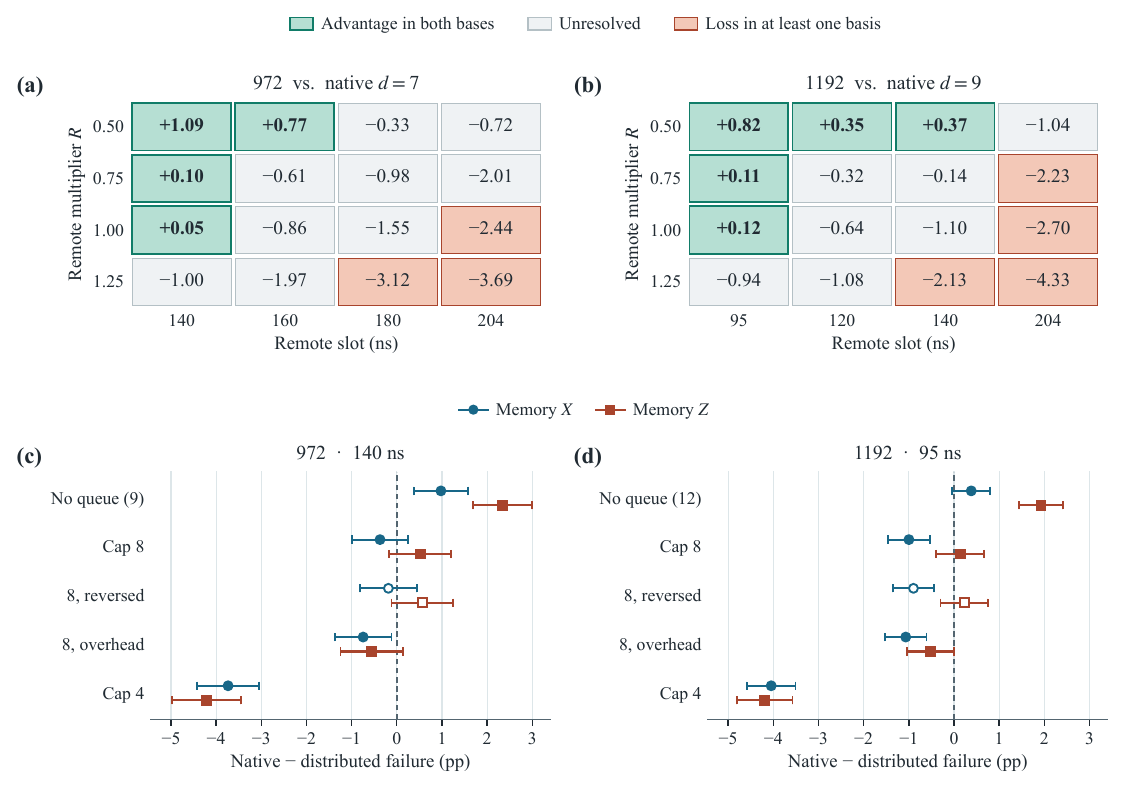}
\caption{Operating conditions at $60~\us$. (a),(b) Each cell gives
$B$ in percentage points for a schedule without queuing. Green
indicates improvement in both bases. Orange indicates a resolved
loss in at least one basis. Gray indicates an inconclusive comparison.
The rows correspond to computational gate fidelities of 99.547\%,
99.320\%, 99.093\%, and 98.867\% from top to bottom.
(c),(d) Independent scheduling tests at $R=1$. Points show
native minus distributed failure by basis. Reversed priority
and added overhead both use a cap of eight. Whiskers and cell
bounds use simultaneous 95\% intervals over 20 schedule
contrasts or 32 grid contrasts per layout, respectively.
OpenAI Codex assisted with the plotting code.}
\label{fig:operating}
\end{figure*}

For each slot duration $\tau_{\rm r}$ we recompute the idle
intervals and round count. We rebuild the binary matching
prior for the chosen timing and $R$ while retaining the
log-odds perturbation scale $\sigma=0.19$. This differs
from the fixed-prior scan in Sec.~\ref{sec:response}.
Equation~\eqref{eq:remote-margin} can guide a scan at fixed
timing, but changing the clock requires a new reference.

At $R=1$, the only positive margins in
Fig.~\ref{fig:operating}(a),(b) occur at 140~ns for 972
and 95~ns for 1192. The margins are only 0.050 and
0.121~pp, both set by $X$. Halving the remote error weight
raises the fidelity to 99.547\% and extends the longest
successful slots on this grid to 160 and 140~ns. Neither
layout clears both bases at 204~ns on the grid. The smaller
752 layout does so in a separate 204-ns scan at $R=0.75$,
with $B=1.17$~pp. It requires an extra DQLR helper
(Appendix~\ref{sec:trajectories}).

A denser scan estimates where the first basis loses its
advantage. At $R=1$ the fitted equality points are
158.5~ns for 972 and 119.3~ns for 1192. Their respective
95\% intervals are $[149.3,168.0]$ and $[109.7,130.2]$~ns.
At fixed 204~ns the fitted error multipliers are 0.597
and 0.234. They correspond to fidelities of 99.46\%
$[99.38,99.53]$ and 99.79\% $[99.69,99.93]$, respectively.
These are local interpolations
with pointwise bootstrap intervals (Appendix~\ref{sec:operating-inference}).
At equality there is no margin. The two scans vary fidelity
and duration independently and do not establish that a
device can reach any specified combination.

\subsection{Concurrency and layout choice}
\label{sec:capacity}

A gate that meets the timing target in isolation can still
delay the memory. A cap $c$ on simultaneous remote gates
splits layer $\ell$ into $\lceil m_\ell/c\rceil$ batches.
Including added reset and synchronization times gives
\begin{equation}
 T_{\rm dist}=865~{\rm ns}+\tau_{\rm r}
 \sum_{\ell=1}^4\left\lceil m_\ell/c\right\rceil
 +t_{\rm reset}+t_{\rm sync}.
 \label{eq:operating-clock}
\end{equation}
The peaks of nine for 972 and twelve for 1192 suffice to
avoid queuing. They count simultaneous operations on disjoint
operands. The physical link count depends on the routing.

In an independent test without queuing at 140 and 95~ns
[Fig.~\ref{fig:operating}(c),(d)], 972 retains a two-basis
advantage with $B=0.375$~pp. For 1192 the $X$ advantage
is $0.381$~pp $[-0.043,0.806]$, leaving that basis unresolved.
At $c=8$, 972 requires five slots per round and 1192 six.
The number of complete rounds falls from 42 to 38 and from
48 to 41, respectively. Both intervals for 972 include zero,
and 1192 loses $0.998$~pp in $X$. Adding reset and
synchronization overhead at $c=8$ puts both layouts behind
in $X$. At $c=4$, both memories lose in both bases by
3.74 to 4.21~pp even without the added overhead.

The fastest distribution of gates across layers depends on $c$.
Consider two distance-11 layouts with 40 remote gates and
204-ns slots. R40 uses $(12,12,8,8)$ gates in successive
layers and C40 uses $(10,10,10,10)$. At $c=10$, C40 takes
four slots versus six for R40. At $c=8$, C40 takes eight
slots versus six for R40. The more balanced layout is now
slower (2,497 versus 2,089~ns per round). This is a timing
comparison only.

The same constraint qualifies the reversal in
Sec.~\ref{sec:ranking}. With $c=12$, A40 still completes
35 rounds in $60~\us$, whereas A56 with $(16,16,12,12)$
completes 28. The measured low-$R$ advantage of A56 used
16-way concurrency. To compare layouts, first construct the
schedule at the available capacity, then measure each
reference failure rate. The gate count controls the fitted
response to $R$ only within the conditions of that fit.

\subsection{Reducing exposure during synchronization}
\label{sec:idle-design}

At fixed 204-ns timing we can separate the effect of
waiting from that of running more rounds. Applying the
42-ns idle-channel substitution of Sec.~\ref{sec:wait}
to data qubits alone gives 972 advantages of 1.16~pp in
$X$ and 2.83~pp in $Z$, with both lower bounds positive.
Applying it only to check ancillas leaves the $X$ advantage
uncertain at $0.78$~pp $[-0.09,1.64]$.

For 1192 neither set of qubits alone suffices in these tests.
Protecting data qubits alone leaves $X$ unresolved at
$-0.21$~pp $[-0.86,0.43]$. Protecting only check ancillas
leaves a deficit of 0.75~pp in $X$. Protecting both gives
$+0.67$ and $+1.76$~pp in the two bases. Thus a design that
protects idling data qubits should also account for the time
that check ancillas wait between contacts.

All four layers retain their original duration and the
remote gates retain their reference noise. This comparison
identifies a target for idle protection without claiming
that a specific control sequence achieves it. Shorter slots
already remove part of the same exposure. Adding the two
gains would count that benefit twice.

\subsection{The price of giving up a second memory}
\label{sec:budget}

Both architectures should use the information available to
the deployed decoder. Table~\ref{tab:deployed} compares the
two bases after upgrading both memories to the full-code
propagation rule of Sec.~\ref{sec:decoding}. The $X$ margin
for 972 is small and sensitive to the interval construction.
Its lower bound is $+0.025$~pp with the paired bootstrap
and $-0.004$~pp with a Bonferroni correction. For 1192
the $X$ interval again includes zero. Mean gains alone would
obscure both qualifications.

\begin{tablehere}
\caption{Full-code propagation at $60~\us$ and $R=1$ without
queuing. Slots last 140~ns for 972 and 95~ns for 1192.
Failure rates are percentages. The intervals for the advantage
in percentage points are simultaneous at 95\%, preserving
pairing across decoders. Each memory uses 16,384 records per basis.}
\label{tab:deployed}
\begin{ruledtabular}
\begin{tabular*}{\columnwidth}{@{\extracolsep{\fill}}lcrrl}
Layout & $b$ & $M_{d,b}$ & $F_{D,b}$ & Advantage (pp)\\
\hline
972  & $X$ & 7.062 & 6.311 & $0.751~[0.025,1.476]$\\
     & $Z$ & 9.021 & 7.104 & $1.917~[1.126,2.707]$\\
\hline
1192 & $X$ & 3.375 & 2.979 & $0.397~[-0.111,0.905]$\\
     & $Z$ & 5.011 & 3.070 & $1.941~[1.371,2.511]$\\
\end{tabular*}
\end{ruledtabular}
\end{tablehere}

Suppose a priority memory must keep failure at or below a common
budget $\varepsilon$ in either basis. Let $U$ and $L_{\rm c}$
denote simultaneous upper and lower bounds on the individual
failure probabilities. A sufficient condition for the larger
patch alone to meet the specification is
\begin{equation}
 \max_b U(F_{D,b})\leq\varepsilon
 <\max_b L_{\rm c}(M_{d,b}).
 \label{eq:budget}
\end{equation}
For 972 the two bounds are 7.67\% and 8.43\%. An 8\% budget
therefore justifies merging two distance-7 modules if the
priority memory takes precedence. For 1192 the bounds are
3.46\% and 4.57\%, admitting a 4\% budget. In the latter
case the native module fails the specification in $Z$.
Meeting the budget does not require a resolved improvement
in the already adequate $X$ basis.

If two jobs compete for the chips, the decision also depends
on their relative value. As a simple example, let a successful
priority storage task be worth one unit and a successful
second task be worth $v$ units. Failures earn zero and the
two bases have equal weight.
For identical modules the expected values are $1-F_D$ when
merged and $(1+v)(1-M_d)$ when separate. Merging is preferable
under this objective only when
\begin{equation}
 v<\frac{M_d-F_D}{1-M_d}.
 \label{eq:second-value}
\end{equation}
The point estimates give break-even values of 1.45\% for
972 and 1.22\% for 1192, relative to the priority task.
These values depend on the assumed payoff. Two equally
valued jobs favor separate operation in both examples.

For a hard reliability requirement, first check the native
memory. If it already meets the budget, keeping the chips
separate preserves both slots. If only the larger patch
meets it, merging buys the required protection at the
cost of one slot. If neither meets it, joining the chips
alone does not solve the storage problem. Near a boundary,
the deciding test is a comparison at the available concurrency
and elapsed time, with the intended decoder on both memories.

\needspace{10\baselineskip}
\section{Conclusion}
\label{sec:conclusion}

In a synchronous circuit, the remote gate fraction can fall
even as the relative cost of distribution grows. Qubits far
from the interface also accumulate errors while waiting. At
distance 11 with 204-ns slots, reducing idle noise on data and check qubits
alone cuts mean failure over $60~\us$ from 6.50\% to 3.19\%.
The schedule, remote gates, and round count stay fixed.

Placement and waiting help set the baseline failure
probability. At fixed timing and decoder priors, the remote
gate count $m$ helps predict the response to remote Pauli
noise through $\chi_b\simeq\kappa_b m/(DL)$. This explains
how a layout with more remote gates can perform better
at low noise and worse at high noise. The relation is
empirical. The tested layouts do not separate gate count
from peak demand.

For a priority state, compare both memories at the required
storage time with the available concurrency and the intended
decoder. Interface leakage reports rarely change the decoded
bit in our tests, and full-code leakage information also
improves the native memory.
Merging is justified by a hard failure budget when the
larger patch meets it in both bases and one module falls
short in at least one. If a single module already suffices,
keeping the chips separate preserves a second logical memory.

\FloatBarrier
\Needspace{14\baselineskip}
\begin{acknowledgments}
We thank Mengyang Li of the School of Physics at
Xidian University for providing access to the supercomputing
platform used for our stabilizer-matching calculations.
This research received no specific funding.
\end{acknowledgments}

\par\smallskip\noindent\textit{Author contributions.}\enspace
Xianglun Ma led all phases of the research. Junyan Zhu
consolidated the results and organized their presentation
during the final stages of the study. Tianhao Ren collected
the initial data. Peihao Huang and Huixin Zhou jointly
supervised the research as project leaders. Qiuhao Chen
and Feng Xiong contributed ideas that shaped the study
at its outset.

\Needspace{11\baselineskip}
\section*{Data availability}
The simulation records and analysis scripts supporting
Figs.~1--9 and Tables~\mbox{I--IX} are publicly available on
Zenodo~\cite{Ma2026Data}. The archive excludes the full
trajectory simulator, the layout optimizer, and complete
shot-by-shot histories. Inquiries about these materials
may be directed to the contact authors.

\Needspace{4\baselineskip}
\section*{Conflicts of interest}
The authors declare no conflicts of interest.

\Needspace{10\baselineskip}
\section*{AI use disclosure}
The authors specified the noise scans and layout comparisons.
They used OpenAI Codex (GPT-6) to help write and run
simulation and analysis code, develop and interpret the
empirical scaling law, prepare figures, and draft and
revise the manuscript. The authors manually reviewed all
code. Reanalysis of the archived records reproduced all
57 analysis tables and all nine figures.

\appendix
\section{Layout, circuit simulation, and inference}
\label{sec:protocol}
\subsection{Layout construction}
\label{sec:placement}

A distance-$D$ patch has $D^2$ data qubits and $(D^2-1)/2$ checks of each
type, $X$ and $Z$. Each module provides the corresponding sites of a
distance-$d$ patch, with $d=D-2$. For $D=7,9,11$, one module has too few
data sites and two suffice. We use both modules to protect one logical
qubit, forgoing the second logical qubit they could store separately.

Figure~\ref{fig:patch-clock} illustrates the construction for $D=9$.
We place the 81 data qubits on distinct data sites, 40 on one module and
41 on the other. A physical ancilla can host a target check only if its
type matches and every local data neighbor in the check support is
accessible through a native coupling. We assume direct access to the
remaining neighbors through remote gates, including at interior sites.

For a fixed placement of the data, the cost of assigning check $s$ to
a candidate ancilla is the number of qubits in its support $N(s)$ on
the other module. A minimum-cost flow assigns every check to one eligible
ancilla, with unit capacity per ancilla. This step minimizes the number of
remote gates for that placement. The outer search over data placements
is heuristic. We use the verified layouts in Table~\ref{tab:resources}
without assuming global optimality.

\subsection{Syndrome extraction and timing}

The circuit preserves the four conflict-free layers of the target patch,
up to a reflection of the lattice. An $X$ ancilla controls its CNOTs and
a $Z$ ancilla is their target. Local interactions use a 42-ns controlled-$Z$
gate with 25-ns Hadamard operations as needed. On a monolithic chip, four
gate layers and five single-qubit windows take 293~ns. Across modules,
each layer occupies a common slot of length $\tau_{\rm r}$, with local
operations fitted inside it and two outer 25-ns windows per round.
Both schedules then allocate 600~ns to concurrent syndrome readout and
data decoupling, 213~ns to data-qubit leakage removal (DQLR)
\cite{Miao2023}, and 2~ns to alignment. A layer with $m_\ell$ remote gates requires
$\lceil m_\ell/c\rceil$ slots if capacity is limited to $c$
simultaneous gates. The baseline uses one slot per layer.

We run $n=\lfloor t/T\rfloor$ complete rounds for a requested
storage time $t$, followed by a data idle of duration $\delta=t-nT$.
Preparation, final basis rotation, and readout lie outside that
interval. Their errors enter the simulated failure probability.

\subsection{Circuit trajectories with explicit leakage}
\label{sec:trajectories}

We compile the schedule into a spacetime graph. An operation is a node
with ordered input and output ports. Edges connect consecutive operations
on the same physical qubit. We fill gaps with idle channels of the corresponding
duration. A two-qubit gate appears once on the graph, even though it
occupies two timelines [Fig.~\ref{fig:patch-clock}(d)].
The local model uses effective coherence times $T_1=68~\us$
and $T_{2,\mathrm{CPMG}}=89~\us$ informed by superconducting memory
measurements~\cite{Google2025}. The 204-ns remote CNOT is modeled from
a separate experiment~\cite{Song2025}.

We track leakage and return~\cite{Wood2018} in a three-level
model. Each port carries a sector label, either
$\mathsf C=\mathrm{span}\{|0\rangle,|1\rangle\}$ or
$\mathsf L=\mathrm{span}\{|2\rangle\}$. A stabilizer state
represents the computational degrees of freedom. For a gate with ideal unitary channel
$\mathcal U_j$ and physical channel $\mathcal E_j$, we isolate the
incremental error acting after the ideal gate,
\begin{equation}
 \mathcal N_j=\mathcal E_j\circ\mathcal U_j^{-1},\qquad
 \mathcal E_j=\mathcal N_j\circ\mathcal U_j .
 \label{eq:incremental}
\end{equation}
Readout, reset, and leakage removal use their physical instruments or
channels directly.

We resolve each operation into branches indexed by its input and output
sectors and, for a measurement, its reported outcome. The trace of each
unnormalized output gives its branch probability. After each operation
we discard intersector coherence~\cite{MarshallKafri2025}.
We approximate each branch by stabilizer operations~\cite{AaronsonGottesman2004},
including conditional Pauli errors, projections, and preparations. Sampling a branch updates
both the state and the sector labels. A leaked data qubit can thus affect
several partners, even across rounds if leakage removal fails.

Leakage removal can use microwave drives~\cite{Battistel2021,MicrowaveLRU2023}
or run during readout~\cite{ReadoutLRU2026}. Our distributed
circuits apply DQLR jointly to each data qubit and a local helper. Layout 752 requires one additional helper outside the
two native patches. The monolithic circuits use the reduced data channel
with a fresh helper and reset their check ancillas separately.

In the noise scans, $L$ scales the weights of nonideal local branches
for computational inputs, including idle errors, assignment errors, and
new leakage. We adjust the ideal branch to keep probabilities normalized.
The multiplier $R$ scales the 15 nonidentity Pauli weights
of a remote CNOT with two computational inputs, keeping their relative
weights fixed. Their total probability is $0.0113329\,R$ in the
reconstructed model. This input sector produces no new leakage.
The reference setting is $L=R=1$. Setting $R=0$ retains the scheduled
waiting and the response to a leaked input. For example, if ancilla 132
has leaked before layer 3 in Fig.~\ref{fig:patch-clock}(d), the dominant
$\mathsf{CL}\to\mathsf{CL}$ branch includes an $S^\dagger$ rotation on
data qubit 15 when that qubit is in $\mathsf C$. This conditional
action is a feature of the channel model. Appendix~\ref{sec:leakage-controls}
traces its consequences and tests its removal.

\subsection{Logical failure and statistical comparisons}
\label{sec:inference}

We prepare and measure the memory in basis $b\in\{X,Z\}$. The baseline
decoder replaces each reported level 2 by an independent fair bit.
Interior detectors compare consecutive outcomes of the same check.
Terminal detectors compare the last compatible check outcomes with
the corresponding data parities. We construct a detector error model
in Stim~\cite{Gidney2021} from the computational-sector Pauli circuit
and decode by correlated matching in PyMatching~\cite{Higgott2025}.
For each reference circuit we perturb the error log odds
$\ln[(1-p)/p]$ by independent zero-mean Gaussian draws of standard
deviation 0.19. We cap the resulting probabilities just below $1/2$
and hold this prior fixed during the interventions and scans
in Secs.~\ref{sec:distance} and \ref{sec:response}. The decoder
has no access to the internal sector labels.
A failure occurs when the predicted logical flip disagrees with
the measured logical observable relative to preparation.
Appendix~\ref{sec:lifetime} describes the fits across round counts
and distances.

For the baseline we use 50,000 stratified bootstrap resamples.
Each resample reuses the same draw for a shared reference. We
form simultaneous 95\% intervals from the maximum absolute
standardized deviation within each family. The basis-specific
family contains 12 contrasts (three layouts, two bases, and two
references). For the means, we include five quantities per layout
(the two failure differences, the two failure ratios, and the
distance gain), three changes for each adjacent pair of layouts
(the cost, $\rho_D$, and $A_D$), and the changes in cost and
$\rho_D$ from 7 to 11, giving 23 comparisons.

For independent intervention samples we propagate binomial
variances separately by basis. An equal-weight mean has variance
$(v_X+v_Z)/4$, with $v_b=\widehat p_b(1-\widehat p_b)/N_b$.
For nonlinear contrasts we use the delta method after cancelling
shared terms. The simultaneous intervals in
Fig.~\ref{fig:distance}(d)--(f) use separate Bonferroni corrections
for each family. All intervals quantify sampling uncertainty
conditional on the circuits, noise model, and decoder priors.

\subsection{Paired decoding with leakage reports}
\label{sec:decoder-inference}

For Sec.~\ref{sec:decoding} the slots of 140 and 95~ns give
rounds of 1,425 and 1,245~ns for 972 and 1192, respectively.
We keep the reference remote noise spectrum. For the 204-ns
comparison of F40/G40 and E40/R40, each check contributes
35 readouts and 34 interround comparisons per record. If
either outcome is 2 the expected binary flip probability is
$1/2$. The main scan uses 16,384 records per layout, basis,
and multiplier.

The leakage test uses 32,768 trajectories per condition and
basis. The paired decoder tests use two batches of 8,192 records
per basis and memory. Each decoder receives the same binary
record and the same realization of the baseline prior perturbation.
Appendix~\ref{sec:decoder-controls} tests prior tuning and
alternative uses of the same records.

We augment the matching model with an indicator for each
eligible level-2 report whose measurement contributes to a
detector. The readout model assigns equal weight to the two
possible binary values. For a flagged check, the propagation
model also groups candidate data faults by report. We trace
each preceding two-qubit contact in the same round and retain
the detector and logical signatures of candidate Pauli errors
on the data partner. We use 4,096 separate calibration records
per memory and basis to estimate report rates and the weight
of propagation. We project excess detector activity conditional
on the report onto the candidate signatures, excluding detectors
directly affected by that measurement. The full-code weight
reaches the imposed cap of 0.75 in every memory and basis.
It is a decoder parameter.

For each comparison in Fig.~\ref{fig:decoder}(a) we resample
counts of repairs, new failures, and unchanged decisions
within each basis and batch. In Fig.~\ref{fig:decoder}(b)
we resample the joint outcomes of binary and full-code matching
within each stratum, independently for the two memories.
We use 200,000 bootstrap replicates and Bonferroni-adjusted
percentile limits within each panel. The permutation test
uses a separate comparison of paired decisions. The switch
counts and the factors in Table~\ref{tab:decisions} are
descriptive.

\subsection{Operating points and uncertainty}
\label{sec:operating-inference}

Figure~\ref{fig:operating} uses differences of independent
proportions with Newcombe intervals constructed from Wilson
score bounds and Bonferroni corrections. Per basis, the grid
uses 32,768 native records and 8,192 to 32,768 distributed
records per setting. The separate 752 scan has 12 contrasts.
The scheduling test has 32,768 records per arm and basis.
At cap eight, the reversed schedule changes only the order
of the batches. The overhead test adds a common reset of
50~ns for 972 or 25~ns for 1192 and distributed-only waits
of 25 or 10~ns, respectively. The added reset has excitation
probability 0.001 for 972 and is ideal for 1192.

The extended scan includes the original grid. Correcting
over all 96 or 98 contrasts for 972 or 1192 gives $X$ lower
bounds of $-0.010$ and $+0.077$~pp at the two nominal
short slots. At 125~ns for 972 and 92~ns for 1192, both
bases clear zero even in these larger families at $R=1$.
To estimate equality at fixed $R=1$, we fit failure linearly
in slot duration over 140--180 and 95--140~ns, respectively.
At 204~ns the analogous fits use $R$ in $[0.40,0.75]$ and
$[0,0.55]$. We fit each basis separately with inverse
binomial variance weights, evaluating each variance at
$(k+1/2)/(n+1)$ for $k$ failures in $n$ trials. For 20,000
binomial resamples we hold the weights fixed, reuse a single
native draw within each basis and take the earlier crossing
of the two increasing fits. Nonpositive slopes contribute
no finite crossing. Percentile bounds quantify sampling
uncertainty conditional on the fit windows.

For Table~\ref{tab:deployed} we resample both decoders jointly
within basis and batch, independently across memories.
We take the maximum absolute standardized deviation over
eight contrasts (two rules, layouts, and bases) in 200,000
replicates. The native data reuse the first half of the
scheduling reference. We also check all eight contrasts
with Bonferroni--Newcombe intervals. Equation~\eqref{eq:budget}
uses Bonferroni-adjusted Wilson bounds for eight absolute
failure rates under full-code propagation.

\Needspace{6\baselineskip}
\subsection{Computational checks}
We used OpenAI Codex (GPT-6) to help implement and
run the circuit simulations, fit the noise response, and
check the statistical analysis. We tested the analysis
scripts in a clean working directory using archived inputs.
The rebuilt CSV files matched the archived tables byte
for byte. The nine figures matched the manuscript figures
pixel for pixel when rendered at 200~dpi.

\section{Lifetime fits and finite-distance crossings}
\label{sec:lifetime}

\subsection{Dependence on the fitting window}

We fit the decay of logical polarization~\cite{OBrien2017}
to the failure counts at each round $r$ in Fig.~\ref{fig:direct-memories}.
For each layout and basis
$b$, we fit a first-round probability $p_{1,b}$ and a bulk
error probability $\epsilon_b$ per subsequent round,
\begin{equation}
 P_b(r)=\tfrac12\left[1-(1-2p_{1,b})(1-2\epsilon_b)^{r-1}\right].
 \label{eq:lifetime-fit}
\end{equation}
We constrain each parameter to $[0,0.25]$ and minimize
the sum of squared residuals, each divided by
$\max\{\hat p(1-\hat p)/n,(0.5/n)^2\}$, with observed
frequency $\hat p$ and $n=1024$ trajectories per point.
For a round of duration $T$, we average the two bulk rates
before computing $\tau=-T/\ln(1-2\bar\epsilon)$.
Every fitted lifetime lies within the sampled time range.
We resample each count from $\mathrm{Binomial}(n,\hat p)$
and repeat the fits and ratio calculation 4000 times.
The 2.5th and 97.5th percentiles give pointwise intervals.

We also discard rounds before $r_0=1,2,3$, or 5 and
refit with $r-1$ replaced by $r-r_0$, allowing an initial
probability up to $1/2$. With leakage, the ratios of
distributed to native lifetime span 1.175--1.213 for 752,
0.931--0.971 for 972, and 0.674--0.678 for 1192. Without
leakage, fits over extended time grids give 1.223, 0.950,
and 0.671 at $r_0=1$. For 972 both full-window intervals
include unity, $[0.880,1.075]$ and $[0.884,1.061]$.
The window ranges describe sensitivity to a fitting choice.
The two leakage settings use separate records.

\subsection{Adding faults to both local and remote gates}

A separate test asks how much additional two-qubit noise
can be tolerated before the ordering by distance changes.
After each local data--check controlled-$Z$ or remote CNOT
with both ports computational, we independently apply a
uniformly chosen nonidentity two-qubit Pauli with total
probability $p$. The background channels remain active.
We use the 204-ns remote slot and run twice as many rounds
as the distance of the encoded patch. Elapsed times therefore
differ across curves. Here $p$ changes both gate classes,
whereas $R$ in Sec.~\ref{sec:response} scales one spectrum.

For each family and basis we fit failure near a common
crossing $p_\times$ to
$a+s_i(p-p_\times)+h(p-p_\times)^2$, with one slope per
distance $i$. We weight the residuals by inverse binomial
variance evaluated at $(k+1/2)/(n+1)$ for $k$ failures in
$n$ trials. The fit windows in percent are $[0.30,0.60]$
for monolithic codes and $[0,0.40]$ or $[0.20,0.45]$ for
distributed codes with or without leakage, respectively.
We profile over 1201 equally spaced candidate crossings and
retain points within 3.84 of the minimum $\chi^2$.

\begin{tablehere}
\caption{Finite-distance crossings in added error $p$ (\%).
Brackets give pointwise 95\% intervals. Monolithic distances
are 7, 9, 11, and 13. The distributed series comprises
752, 972, and 1192. A dash indicates lack of fit.}
\label{tab:crossings}
\small
\begin{ruledtabular}
\begin{tabular*}{\columnwidth}{@{\extracolsep{\fill}}lcc}
Family, basis & Leakage on & Leakage off\\
\hline
Mono., $X$ & $0.455~[0.426,0.490]$ & $0.553~[0.538,0.572]$\\
Mono., $Z$ & $0.419~[0.394,0.443]$ & $0.493~[0.483,0.503]$\\
Dist., $X$ & $0.250~[0.216,0.292]$ & ---\\
Dist., $Z$ & $0.186~[0.159,0.210]$ & $0.300~[0.287,0.311]$\\
\end{tabular*}
\end{ruledtabular}
\end{tablehere}

For distributed $X$ memory without leakage, the common
fit fails a goodness-of-fit test ($p$-value $5.6\times10^{-6}$).
Linear fits to the adjacent differences over $[0.30,0.50]$
and $[0.25,0.45]$ percent give distinct zeros at 0.406\%
$[0.386,0.439]$ for 752 versus 972 and 0.306\%
$[0.283,0.326]$ for 972 versus 1192. The intervals follow by
inverting the pointwise normal test for a zero difference. This drift
limits the interpretation of Table~\ref{tab:crossings} to
the simulated sizes. We infer no asymptotic threshold.

\section{Robustness of the remote-noise response}
\label{sec:robustness}

\subsection{Predicting changes at an omitted distance}

The fit of Sec.~\ref{sec:response} uses a binomial count at
each setting. Write $z_i$ for a candidate scale, $i=(D,b,L)$
and $a_i$ for a free intercept. The inverse transformation is
\begin{equation}
 P_{i,R}=\frac{1-\exp\{-\exp[a_i+\kappa_b z_i(R-1)]\}}{2}.
 \label{eq:binomial-fit}
\end{equation}
Thus each $R=1$ count enters the likelihood once even when
several differences share it. With $z_i=(m/D)(D/9)^{1-\alpha}
L^{-\gamma}$, fitting both exponents reduces deviance from
80.11 on 82 degrees of freedom to 77.46 on 80.

To test the distance dependence, we omit one distance and
estimate both slopes from the 20 settings at $L=1$ for the
other two distances. At the omitted distance we use the
measured $R=1$ probability separately for each $(b,L)$
and predict the remaining 28 probabilities. Repeating this
procedure for all three distances gives 84 predictions.
The training sets overlap and the predictions share reference
measurements. This retrospective test evaluates changes from
a measured baseline. Figure~\ref{fig:response}(c),(d) instead
tests changes across layouts at a single distance.

\begin{tablehere}
\caption{Response models. The deviance uses all 120 settings
(82 degrees of freedom). The mean absolute error (MAE) uses
the 84 predictions with a distance omitted from slope fitting.
The last row omits the dependence of the slope on $L$.}
\label{tab:validation}
\begin{ruledtabular}
\begin{tabular*}{\columnwidth}{@{\extracolsep{\fill}}lcc}
Scale $z_i$ & Deviance & MAE (pp)\\
\hline
$m/(DL)$       & 80.1 & 0.544\\
$m/[(D-1)L]$   & 85.3 & 0.587\\
$1/L$          & 112.2 & 0.669\\
$m/L$          & 138.9 & 0.815\\
$f_{\rm r}/L$  & 204.8 & 1.160\\
$m/D$          & 199.9 & 0.806\\
\end{tabular*}
\end{ruledtabular}
\end{tablehere}

For $m/(DL)$ the MAE is 0.367~pp for the 24 predictions at
$L=1$ and 0.615~pp for the other 60. The largest absolute
error is 2.366~pp. Table~\ref{tab:validation} disfavors the
remote fraction alone. The small difference between the first
two rows leaves the precise distance dependence uncertain.

\subsection{Gate counts and transfer of the fitted coefficients}
\label{sec:count-check}

For A48X, A48Z, and A56, define the span as the mean of
$P_{b,2}-P_{b,0}$ over the six implementation--basis pairs.
We subtract each predicted span from the observed span.
The shortfalls are 2.04~pp $[1.63,2.45]$ with $m=40$
and 0.47~pp $[-0.02,0.95]$ with the actual counts.
In 20,000 bootstrap replicates we draw independent binomial
counts at the observed rates and original sample sizes,
refit the calibration grid, and use the same resampled
reference for both endpoints and both predictions. We take
the 1.25th and 98.75th percentiles to form approximate
simultaneous 95\% intervals for the two contrasts (Bonferroni).
These intervals quantify sampling uncertainty conditional
on the chosen circuits and priors.

The alternative calibration in Sec.~\ref{sec:prediction}
uses 30 counts from the five $m=40$ implementations at
$D=11$, $L=1$. It gives $(\kappa_X,\kappa_Z)=(0.1749,0.1046)$.
Using the actual counts reduces 10 of the 12 absolute errors.
Neither calibration uses the higher-count endpoints to
estimate the coefficients.

To investigate the signed residuals, we fit all 48 counts
from the eight implementations, allowing an intercept for
each implementation and basis. This gives
$(\kappa_X,\kappa_Z)=(0.1742,0.1010)$, about 10\% above
the original estimates. In a joint fit to the grid and
the eight implementations, we retain separate intercepts
throughout. Allowing the two data sets to have separate
coefficient pairs reduces binomial deviance by 16.29 for
two extra parameters (nominal $p=0.00029$).

Restricting the calibration grid to $L=1$ reduces the
deviance difference to 4.30. Restricting it further to
$D=11$ gives 0.43. Only ten calibration counts remain,
and the sampled $R$ values and shot counts still differ.
These overlapping, exploratory comparisons neither establish
equal coefficients nor identify a layout effect. All primary
predictions in Sec.~\ref{sec:prediction} use the original
grid coefficients.

\subsection{Changing decoder priors}

In a separate scan at $L=1$ with the same 204-ns slots, we
rebuild the decoder prior at each $R$. Across 56 settings
and 737,280 trajectories, $z_i=m/D$ gives a deviance of 60.21
on 48 degrees of freedom. Allowing a separate slope for
each $(D,b)$ gives 47.57 on 44. The difference of 12.65
on four degrees of freedom gives a nominal $p$-value of
0.013. For comparison, on the 30 fixed-prior settings at
$L=1$ the corresponding difference is only 0.95 on four
degrees of freedom. The grid and shot counts also differ from those of
Sec.~\ref{sec:response}, so the comparison cannot isolate
the effect of the prior. It motivates direct evaluation of
the operating points in Sec.~\ref{sec:operating}.

\subsection{Location, count, and concurrent demand}

At $D=11$, $L=R=1$ and 204~ns, we compare placements with
40 remote gates in two batches of 16,384 trajectories per
basis and layout. The first batch gives $-0.040$ and
$+0.235$~pp for the differences F40 minus G40 and E40 minus
R40 in mean failure. In the repeat the differences are
$-0.314$~pp $[-0.743,0.114]$ and $+0.204$~pp
$[-0.223,0.632]$. We use independent binomial variances
and Bonferroni correction for the two contrasts per batch.
These intervals allow differences of several tenths of a
percentage point. They do not establish equivalence.

For the four A layouts we compute the endpoint slope
$\beta_i$ after averaging the failure probabilities over
bases. With standard errors $s_i$, we minimize
$\sum_i[(\beta_i-a x_i)/s_i]^2$ over $a$. A constant
predictor gives 56.41 on three degrees of freedom. Gate
count $x_i=m_i$ gives 0.78 and peak demand
$x_i=\max_\ell m_{i,\ell}$ gives 1.17. The peak equals
$m_i/4+2$ throughout this series. Both predictors describe
the observed variation, so the slope data alone cannot
determine which quantity controls it.

\section{Leakage paths and channel controls}
\label{sec:leakage-controls}

\subsection{How a disturbance crosses the interface}

\begin{figure*}[t]
\centering
\includegraphics[width=.965\textwidth]{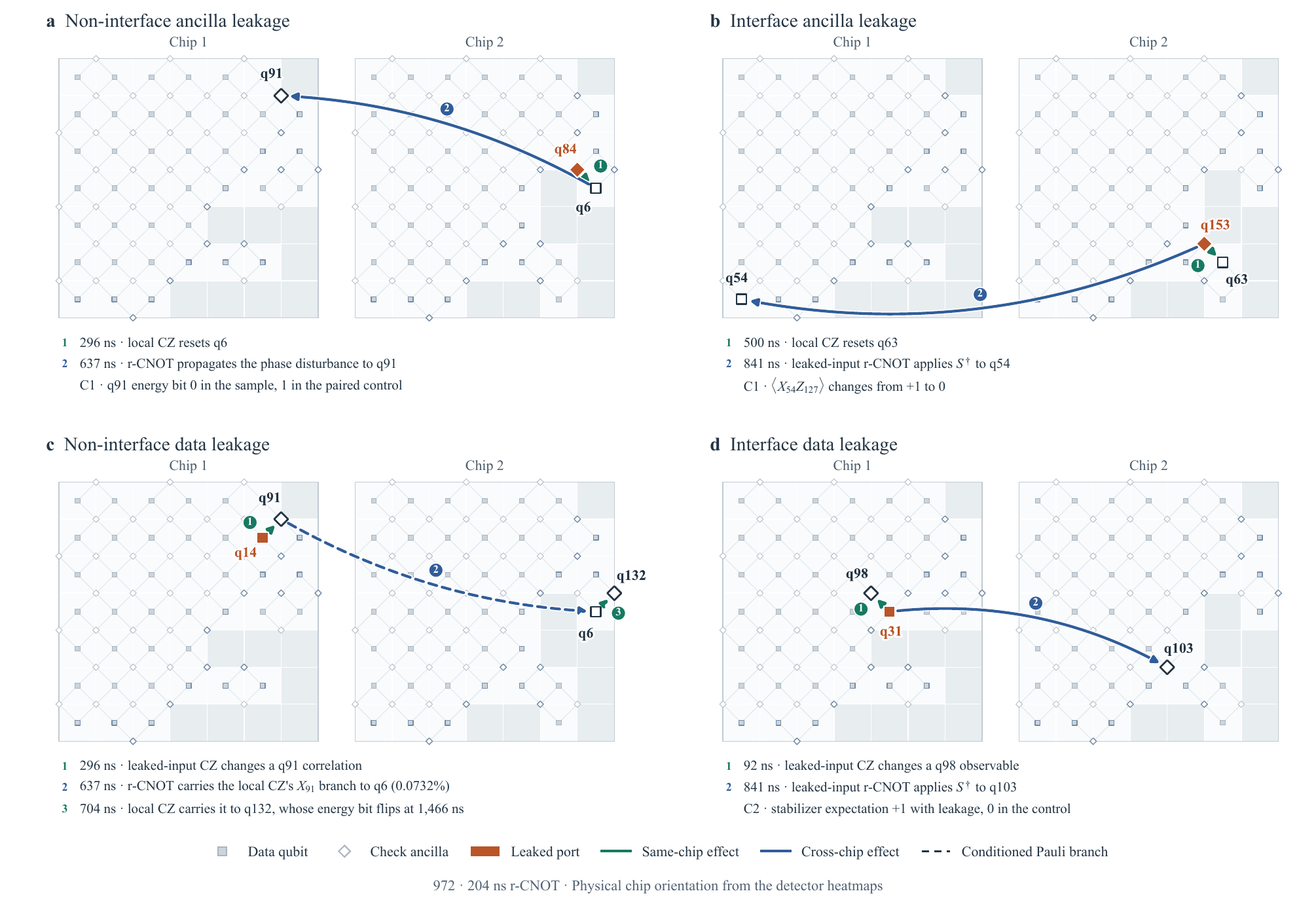}
\caption{Cross-chip effects of leakage in 972 with a 204-ns slot.
The two grids in each panel show the physical chips. Orange marks a
leaked port, green a local effect and blue an effect across the link.
(a),(b) A check ancilla leaks away from or at the interface.
(c),(d) A data qubit enters the round leaked away from or at the
interface. The dashed path in (c) follows a specified Pauli branch.
Times denote operation end times within the round. The examples
illustrate allowed paths and carry no frequency information.
OpenAI Codex assisted with the code for drawing the recorded paths.}
\label{fig:routes}
\end{figure*}

A leaked ancilla can induce correlated data errors across
the support of a check~\cite{FowlerLeakage2013,BrownLeakage2019}.
Figure~\ref{fig:routes} traces four paths in the simulated
circuit for 972. A disturbance can reach the other chip
without transferring leakage population between chips.
In Fig.~\ref{fig:routes}(a), a local controlled-$Z$ leaves
check $q_{84}$ leaked and prepares data qubit $q_6$ in
$\lvert0\rangle$ instead of $\lvert1\rangle$ in a paired
control. The next Hadamard maps the relative $X_6$ to $Z_6$.
The remote CNOT with control $q_{91}$ and target $q_6$
then propagates this difference to $q_{91}$.

In panel (b), the leaked check itself participates in the
remote gate. A local controlled-$Z$ at 500~ns leaves
$q_{153}$ leaked. At 841~ns the leaked-target branch applies
$S^\dagger$ to $q_{54}$ on the opposite chip. The report of
level 2 follows at 1466~ns. In panel (c), for data qubit
$q_{14}$ already leaked, we condition on the $X_{91}$
branch of a local gate, of weight $7.319\times10^{-4}$.
The remote CNOT takes $X_{91}$ to $X_{91}X_6$ and the
next controlled-$Z$ adds $Z_{132}$. In panel (d), leaked
data qubit $q_{31}$ acts directly through the remote gate
and induces $S^\dagger$ on $q_{103}$.

Active leakage removal can also leave a residual population.
In one $X$-memory trajectory, $q_7$ leaks during the first
removal step and remains leaked after the second, paired
with $q_{132}$. In the third round a remote gate applies
$S^\dagger$ to $q_{92}$ before $q_7$ returns to the
computational sector. A single readout flag need not locate
the origin or the full extent of the disturbance.

\subsection{Selective suppression of remote faults}

To measure the importance of the direct partner action, we
compare four arms at $60~\us$ with fixed nominal decoder
priors. The first uses the reference channel. The second
sets $R=0.75$. The third suppresses the phase rotation and
Pauli action on the computational partner in the dominant
branch with one leaked input. It retains sector transitions,
projection and preparation, residual branches, and omission
of the ideal two-qubit action on leaked inputs. The fourth
combines both changes.

We average equally over both bases and three slots per
layout, 140, 158, and 175~ns for 972 and 95, 120, and
135~ns for 1192. Each stratum contains 8192 trajectories
per arm. The four arms share random streams. We use
within-stratum paired variances and add independent
variances for the separate comparison without leakage.
Normal intervals use a Bonferroni correction over five
contrasts for each layout and for their pooled mean.

For a paired comparison, let $d_{ij}$ be a difference
of failure indicators on trajectory $j$ in stratum $i$, and
let $s_i^2$ be its sample variance. The estimate in percentage
points and its standard error are
\begin{equation}
 \widehat\Delta=\frac{100}{6}\sum_{i=1}^6\bar d_i,\qquad
 \mathrm{SE}(\widehat\Delta)=\frac{100}{6}
 \sqrt{\sum_{i=1}^6\frac{s_i^2}{8192}}.
 \label{eq:paired-channel}
\end{equation}
Differencing the interventions within each trajectory
cancels their shared reference.

\begin{tablehere}
\caption{Reduction in mean failure (pp) relative to the
reference channel. The contrast in row four is the first
row minus the second. The last row uses an independent
simulation without leakage throughout the circuit. Brackets
give simultaneous 95\% intervals over 15 contrasts.}
\label{tab:channel-controls}
\small
\begin{ruledtabular}
\begin{tabular*}{\columnwidth}{@{\extracolsep{\fill}}lcc}
Change & 972 & 1192\\
\hline
\noalign{\vskip 4pt}
$R=0.75$ & \shortstack{$0.663$\\$[0.289,1.037]$} &
 \shortstack{$0.645$\\$[0.358,0.931]$}\\[3pt]
Partner action off & \shortstack{$0.020$\\$[-0.084,0.125]$} &
 \shortstack{$-0.053$\\$[-0.165,0.059]$}\\[3pt]
Both changes & \shortstack{$0.667$\\$[0.290,1.045]$} &
 \shortstack{$0.586$\\$[0.295,0.877]$}\\[3pt]
Difference & \shortstack{$0.643$\\$[0.266,1.020]$} &
 \shortstack{$0.698$\\$[0.408,0.988]$}\\[3pt]
All leakage off & \shortstack{$2.161$\\$[1.699,2.622]$} &
 \shortstack{$1.308$\\$[0.986,1.630]$}\\
\end{tabular*}
\end{ruledtabular}
\end{tablehere}

Reducing the computational-input Pauli weight gives a
larger gain than suppressing the selected partner action
in both layouts (Table~\ref{tab:channel-controls}). Global
leakage removal has a much larger effect than this local
intervention. The global comparison averages across three
slots, whereas Sec.~\ref{sec:decoding} reports one slot per
layout. Neither comparison assigns all leakage damage to
a single propagation path.

\subsection{Fault counts and Pauli composition}

In separate $60$-\us{} $X$-memory samples of 8192 trajectories
at 140 and 95~ns, remote gates account for 7.16\% and
7.43\% of recorded physical faults for 972 and 1192.
Idles during interactions, readout, and the rest of the
circuit together account for 33.90\% and 32.52\%.
These counts do not measure contributions to logical failure.

To test what a scalar gate fidelity leaves unspecified, we
move all remote $X$ and $Z$ factors to either $X$ or $Z$,
preserving the identity weight, the affected qubits and all
$Y$ factors. We run 8192 trajectories per basis and endpoint
for 50 rounds with active leakage removal. Subtracting the
$X$-rich endpoint from the $Z$-rich endpoint gives
$(+2.47,-4.76)$~pp for 972 and $(+2.17,-2.54)$~pp for
1192, in $(X,Z)$ order. All four intervals exclude zero
after correction over 24 contrasts. The opposite signs
explain why a single average over bases can conceal a
material change in protection at fixed fidelity.

\raggedbottom
\section{Additional tests of interface decoding}
\label{sec:decoder-controls}

\subsection{Tuning on separate records}

At 140~ns for 972 and 95~ns for 1192, we vary the interface
prior perturbation $\sigma$ and the propagation weight
$\lambda$ assigned after a flag. The nominal pair is
$(0.19,0.75)$, with $\sigma=0.19$ outside the interface.
With 8192 screening records per basis, the lowest mean
failure occurs at $(0.15,1.00)$ for 972 and $(0.10,0.98)$
for 1192. On 8192 reserved records per basis, the reductions
relative to the nominal pair are $0.085$~pp $[-0.037,0.208]$
and $0.018$~pp $[-0.104,0.140]$. With a second realization
of the prior perturbation on the same reserved records the
estimates are $-0.061$ and $-0.037$~pp. We adjust for five
paired comparisons per realization. Neither selected setting
gives a resolved improvement on the reserved records.

\subsection{History and correlated remote faults}

We compare three variants with the interface propagation
decoder. A hidden Markov model uses the syndrome history
to infer leakage~\cite{Varbanov2020}. A second variant
proposes a correlated remote fault using detector signatures
identified by the ideal-remote-gate control. A third accepts
such a proposal only when its local joint posterior exceeds
$1/2$.

The six batches of 8192 records per basis include the two
batches in Sec.~\ref{sec:decoding} and the screening and
reserved records above. We use 100,000 paired bootstrap
replicates stratified by basis and batch for both tests in
this appendix, with separate comparison families. For 972
the posterior cut never changes a decision. We combine
exact upper bounds on disagreement in each stratum to avoid
a zero-width interval.

\par\vfil\penalty-10000\relax
\begin{tablehere}
\caption{Reduction in mean failure (pp) relative to interface
propagation. Each entry uses 98,304 paired records per layout.
Brackets give simultaneous 95\% intervals for six comparisons.}
\label{tab:variants}
\small
\begin{ruledtabular}
\begin{tabular*}{\columnwidth}{@{\extracolsep{\fill}}lcc}
Variant & 972 & 1192\\
\hline
\noalign{\vskip 4pt}
History & \shortstack{$+0.001$\\$[-0.012,0.014]$} &
 \shortstack{$0.000$\\$[-0.008,0.008]$}\\[3pt]
Remote fault & \shortstack{$-0.015$\\$[-0.036,0.004]$} &
 \shortstack{$-0.026$\\$[-0.044,-0.010]$}\\[3pt]
Posterior cut & \shortstack{$0.000$\\$[-0.089,0.089]$} &
 \shortstack{$-0.018$\\$[-0.035,-0.004]$}\\
\end{tabular*}
\end{ruledtabular}
\end{tablehere}

Table~\ref{tab:variants} shows why detecting an additional
fault signature need not help. For 1192, proposing a remote
fault repairs seven decisions and introduces 33 failures.
With the posterior cut we count seven repairs and 25 new
failures. This comparison constrains the specific decision
rules tested here. It leaves open how much information a
joint decoder could extract from the same records.

\interlinepenalty=10000\relax
\bibliography{references}

\begin{thebibliography}{46}%
\makeatletter
\providecommand \@ifxundefined [1]{%
 \@ifx{#1\undefined}
}%
\providecommand \@ifnum [1]{%
 \ifnum #1\expandafter \@firstoftwo
 \else \expandafter \@secondoftwo
 \fi
}%
\providecommand \@ifx [1]{%
 \ifx #1\expandafter \@firstoftwo
 \else \expandafter \@secondoftwo
 \fi
}%
\providecommand \natexlab [1]{#1}%
\providecommand \enquote  [1]{``#1''}%
\providecommand \bibnamefont  [1]{#1}%
\providecommand \bibfnamefont [1]{#1}%
\providecommand \citenamefont [1]{#1}%
\providecommand \href@noop [0]{\@secondoftwo}%
\providecommand \href [0]{\begingroup \@sanitize@url \@href}%
\providecommand \@href[1]{\@@startlink{#1}\@@href}%
\providecommand \@@href[1]{\endgroup#1\@@endlink}%
\providecommand \@sanitize@url [0]{\catcode `\\12\catcode `\$12\catcode
  `\&12\catcode `\#12\catcode `\^12\catcode `\_12\catcode `\%12\relax}%
\providecommand \@@startlink[1]{}%
\providecommand \@@endlink[0]{}%
\providecommand \url  [0]{\begingroup\@sanitize@url \@url }%
\providecommand \@url [1]{\endgroup\@href {#1}{\urlprefix }}%
\providecommand \urlprefix  [0]{URL }%
\providecommand \Eprint [0]{\href }%
\providecommand \doibase [0]{https://doi.org/}%
\providecommand \selectlanguage [0]{\@gobble}%
\providecommand \bibinfo  [0]{\@secondoftwo}%
\providecommand \bibfield  [0]{\@secondoftwo}%
\providecommand \translation [1]{[#1]}%
\providecommand \BibitemOpen [0]{}%
\providecommand \bibitemStop [0]{}%
\providecommand \bibitemNoStop [0]{.\EOS\space}%
\providecommand \EOS [0]{\spacefactor3000\relax}%
\providecommand \BibitemShut  [1]{\csname bibitem#1\endcsname}%
\let\auto@bib@innerbib\@empty
\bibitem [{\citenamefont {Dennis}\ \emph {et~al.}(2002)\citenamefont {Dennis},
  \citenamefont {Kitaev}, \citenamefont {Landahl},\ and\ \citenamefont
  {Preskill}}]{Dennis2002}%
  \BibitemOpen
  \bibfield  {author} {\bibinfo {author} {\bibfnamefont {E.}~\bibnamefont
  {Dennis}}, \bibinfo {author} {\bibfnamefont {A.}~\bibnamefont {Kitaev}},
  \bibinfo {author} {\bibfnamefont {A.}~\bibnamefont {Landahl}},\ and\ \bibinfo
  {author} {\bibfnamefont {J.}~\bibnamefont {Preskill}},\ }\bibfield  {title}
  {\bibinfo {title} {Topological quantum memory},\ }\href
  {https://doi.org/10.1063/1.1499754} {\bibfield  {journal} {\bibinfo
  {journal} {J. Math. Phys.}\ }\textbf {\bibinfo {volume} {43}},\ \bibinfo
  {pages} {4452} (\bibinfo {year} {2002})}\BibitemShut {NoStop}%
\bibitem [{\citenamefont {Fowler}\ \emph {et~al.}(2012)\citenamefont {Fowler},
  \citenamefont {Mariantoni}, \citenamefont {Martinis},\ and\ \citenamefont
  {Cleland}}]{Fowler2012}%
  \BibitemOpen
  \bibfield  {author} {\bibinfo {author} {\bibfnamefont {A.~G.}\ \bibnamefont
  {Fowler}}, \bibinfo {author} {\bibfnamefont {M.}~\bibnamefont {Mariantoni}},
  \bibinfo {author} {\bibfnamefont {J.~M.}\ \bibnamefont {Martinis}},\ and\
  \bibinfo {author} {\bibfnamefont {A.~N.}\ \bibnamefont {Cleland}},\
  }\bibfield  {title} {\bibinfo {title} {Surface codes: {T}owards practical
  large-scale quantum computation},\ }\href
  {https://doi.org/10.1103/PhysRevA.86.032324} {\bibfield  {journal} {\bibinfo
  {journal} {Phys. Rev. A}\ }\textbf {\bibinfo {volume} {86}},\ \bibinfo
  {pages} {032324} (\bibinfo {year} {2012})}\BibitemShut {NoStop}%
\bibitem [{\citenamefont {Bravyi}\ and\ \citenamefont
  {Vargo}(2013)}]{BravyiVargo2013}%
  \BibitemOpen
  \bibfield  {author} {\bibinfo {author} {\bibfnamefont {S.}~\bibnamefont
  {Bravyi}}\ and\ \bibinfo {author} {\bibfnamefont {A.}~\bibnamefont {Vargo}},\
  }\bibfield  {title} {\bibinfo {title} {Simulation of rare events in quantum
  error correction},\ }\href {https://doi.org/10.1103/PhysRevA.88.062308}
  {\bibfield  {journal} {\bibinfo  {journal} {Phys. Rev. A}\ }\textbf {\bibinfo
  {volume} {88}},\ \bibinfo {pages} {062308} (\bibinfo {year}
  {2013})}\BibitemShut {NoStop}%
\bibitem [{\citenamefont {Krinner}\ \emph {et~al.}(2022)\citenamefont
  {Krinner}, \citenamefont {Lacroix}, \citenamefont {Remm}, \citenamefont
  {Di~Paolo}, \citenamefont {Genois}, \citenamefont {Leroux}, \citenamefont
  {Hellings}, \citenamefont {Lazar}, \citenamefont {Swiadek}, \citenamefont
  {Herrmann} \emph {et~al.}}]{Krinner2022}%
  \BibitemOpen
  \bibfield  {author} {\bibinfo {author} {\bibfnamefont {S.}~\bibnamefont
  {Krinner}}, \bibinfo {author} {\bibfnamefont {N.}~\bibnamefont {Lacroix}},
  \bibinfo {author} {\bibfnamefont {A.}~\bibnamefont {Remm}}, \bibinfo {author}
  {\bibfnamefont {A.}~\bibnamefont {Di~Paolo}}, \bibinfo {author}
  {\bibfnamefont {E.}~\bibnamefont {Genois}}, \bibinfo {author} {\bibfnamefont
  {C.}~\bibnamefont {Leroux}}, \bibinfo {author} {\bibfnamefont
  {C.}~\bibnamefont {Hellings}}, \bibinfo {author} {\bibfnamefont
  {S.}~\bibnamefont {Lazar}}, \bibinfo {author} {\bibfnamefont
  {F.}~\bibnamefont {Swiadek}}, \bibinfo {author} {\bibfnamefont
  {J.}~\bibnamefont {Herrmann}}, \emph {et~al.},\ }\bibfield  {title} {\bibinfo
  {title} {Realizing repeated quantum error correction in a distance-three
  surface code},\ }\href {https://doi.org/10.1038/s41586-022-04566-8}
  {\bibfield  {journal} {\bibinfo  {journal} {Nature}\ }\textbf {\bibinfo
  {volume} {605}},\ \bibinfo {pages} {669} (\bibinfo {year}
  {2022})}\BibitemShut {NoStop}%
\bibitem [{\citenamefont {Zhao}\ \emph {et~al.}(2022)\citenamefont {Zhao},
  \citenamefont {Ye}, \citenamefont {Huang}, \citenamefont {Zhang},
  \citenamefont {Wu}, \citenamefont {Guan}, \citenamefont {Zhu}, \citenamefont
  {Wei}, \citenamefont {He}, \citenamefont {Cao} \emph {et~al.}}]{Zhao2022}%
  \BibitemOpen
  \bibfield  {author} {\bibinfo {author} {\bibfnamefont {Y.}~\bibnamefont
  {Zhao}}, \bibinfo {author} {\bibfnamefont {Y.}~\bibnamefont {Ye}}, \bibinfo
  {author} {\bibfnamefont {H.-L.}\ \bibnamefont {Huang}}, \bibinfo {author}
  {\bibfnamefont {Y.}~\bibnamefont {Zhang}}, \bibinfo {author} {\bibfnamefont
  {D.}~\bibnamefont {Wu}}, \bibinfo {author} {\bibfnamefont {H.}~\bibnamefont
  {Guan}}, \bibinfo {author} {\bibfnamefont {Q.}~\bibnamefont {Zhu}}, \bibinfo
  {author} {\bibfnamefont {Z.}~\bibnamefont {Wei}}, \bibinfo {author}
  {\bibfnamefont {T.}~\bibnamefont {He}}, \bibinfo {author} {\bibfnamefont
  {S.}~\bibnamefont {Cao}}, \emph {et~al.},\ }\bibfield  {title} {\bibinfo
  {title} {Realization of an error-correcting surface code with superconducting
  qubits},\ }\href {https://doi.org/10.1103/PhysRevLett.129.030501} {\bibfield
  {journal} {\bibinfo  {journal} {Phys. Rev. Lett.}\ }\textbf {\bibinfo
  {volume} {129}},\ \bibinfo {pages} {030501} (\bibinfo {year}
  {2022})}\BibitemShut {NoStop}%
\bibitem [{\citenamefont {{Google Quantum AI}}(2023)}]{Acharya2023}%
  \BibitemOpen
  \bibfield  {author} {\bibinfo {author} {\bibnamefont {{Google Quantum AI}}},\
  }\bibfield  {title} {\bibinfo {title} {Suppressing quantum errors by scaling
  a surface code logical qubit},\ }\href
  {https://doi.org/10.1038/s41586-022-05434-1} {\bibfield  {journal} {\bibinfo
  {journal} {Nature}\ }\textbf {\bibinfo {volume} {614}},\ \bibinfo {pages}
  {676} (\bibinfo {year} {2023})}\BibitemShut {NoStop}%
\bibitem [{\citenamefont {{Google Quantum AI and
  Collaborators}}(2025)}]{Google2025}%
  \BibitemOpen
  \bibfield  {author} {\bibinfo {author} {\bibnamefont {{Google Quantum AI and
  Collaborators}}},\ }\bibfield  {title} {\bibinfo {title} {Quantum error
  correction below the surface code threshold},\ }\href
  {https://doi.org/10.1038/s41586-024-08449-y} {\bibfield  {journal} {\bibinfo
  {journal} {Nature}\ }\textbf {\bibinfo {volume} {638}},\ \bibinfo {pages}
  {920} (\bibinfo {year} {2025})}\BibitemShut {NoStop}%
\bibitem [{\citenamefont {Nickerson}\ \emph {et~al.}(2013)\citenamefont
  {Nickerson}, \citenamefont {Li},\ and\ \citenamefont
  {Benjamin}}]{Nickerson2013}%
  \BibitemOpen
  \bibfield  {author} {\bibinfo {author} {\bibfnamefont {N.~H.}\ \bibnamefont
  {Nickerson}}, \bibinfo {author} {\bibfnamefont {Y.}~\bibnamefont {Li}},\ and\
  \bibinfo {author} {\bibfnamefont {S.~C.}\ \bibnamefont {Benjamin}},\
  }\bibfield  {title} {\bibinfo {title} {Topological quantum computing with a
  very noisy network and local error rates approaching one percent},\ }\href
  {https://doi.org/10.1038/ncomms2773} {\bibfield  {journal} {\bibinfo
  {journal} {Nat. Commun.}\ }\textbf {\bibinfo {volume} {4}},\ \bibinfo {pages}
  {1756} (\bibinfo {year} {2013})}\BibitemShut {NoStop}%
\bibitem [{\citenamefont {Nickerson}\ \emph {et~al.}(2014)\citenamefont
  {Nickerson}, \citenamefont {Fitzsimons},\ and\ \citenamefont
  {Benjamin}}]{Nickerson2014}%
  \BibitemOpen
  \bibfield  {author} {\bibinfo {author} {\bibfnamefont {N.~H.}\ \bibnamefont
  {Nickerson}}, \bibinfo {author} {\bibfnamefont {J.~F.}\ \bibnamefont
  {Fitzsimons}},\ and\ \bibinfo {author} {\bibfnamefont {S.~C.}\ \bibnamefont
  {Benjamin}},\ }\bibfield  {title} {\bibinfo {title} {Freely scalable quantum
  technologies using cells of 5-to-50 qubits with very lossy and noisy photonic
  links},\ }\href {https://doi.org/10.1103/PhysRevX.4.041041} {\bibfield
  {journal} {\bibinfo  {journal} {Phys. Rev. X}\ }\textbf {\bibinfo {volume}
  {4}},\ \bibinfo {pages} {041041} (\bibinfo {year} {2014})}\BibitemShut
  {NoStop}%
\bibitem [{\citenamefont {Li}\ and\ \citenamefont {Benjamin}(2016)}]{Li2016}%
  \BibitemOpen
  \bibfield  {author} {\bibinfo {author} {\bibfnamefont {Y.}~\bibnamefont
  {Li}}\ and\ \bibinfo {author} {\bibfnamefont {S.~C.}\ \bibnamefont
  {Benjamin}},\ }\bibfield  {title} {\bibinfo {title} {Hierarchical surface
  code for network quantum computing with modules of arbitrary size},\ }\href
  {https://doi.org/10.1103/PhysRevA.94.042303} {\bibfield  {journal} {\bibinfo
  {journal} {Phys. Rev. A}\ }\textbf {\bibinfo {volume} {94}},\ \bibinfo
  {pages} {042303} (\bibinfo {year} {2016})}\BibitemShut {NoStop}%
\bibitem [{\citenamefont {Gold}\ \emph {et~al.}(2021)\citenamefont {Gold},
  \citenamefont {Paquette}, \citenamefont {Stockklauser}, \citenamefont
  {Reagor}, \citenamefont {Alam}, \citenamefont {Bestwick}, \citenamefont
  {Didier}, \citenamefont {Nersisyan}, \citenamefont {Oruc}, \citenamefont
  {Razavi} \emph {et~al.}}]{Gold2021}%
  \BibitemOpen
  \bibfield  {author} {\bibinfo {author} {\bibfnamefont {A.}~\bibnamefont
  {Gold}}, \bibinfo {author} {\bibfnamefont {J.~P.}\ \bibnamefont {Paquette}},
  \bibinfo {author} {\bibfnamefont {A.}~\bibnamefont {Stockklauser}}, \bibinfo
  {author} {\bibfnamefont {M.~J.}\ \bibnamefont {Reagor}}, \bibinfo {author}
  {\bibfnamefont {M.~S.}\ \bibnamefont {Alam}}, \bibinfo {author}
  {\bibfnamefont {A.}~\bibnamefont {Bestwick}}, \bibinfo {author}
  {\bibfnamefont {N.}~\bibnamefont {Didier}}, \bibinfo {author} {\bibfnamefont
  {A.}~\bibnamefont {Nersisyan}}, \bibinfo {author} {\bibfnamefont
  {F.}~\bibnamefont {Oruc}}, \bibinfo {author} {\bibfnamefont {A.}~\bibnamefont
  {Razavi}}, \emph {et~al.},\ }\bibfield  {title} {\bibinfo {title}
  {Entanglement across separate silicon dies in a modular superconducting qubit
  device},\ }\href {https://doi.org/10.1038/s41534-021-00484-1} {\bibfield
  {journal} {\bibinfo  {journal} {npj Quantum Inf.}\ }\textbf {\bibinfo
  {volume} {7}},\ \bibinfo {pages} {142} (\bibinfo {year} {2021})}\BibitemShut
  {NoStop}%
\bibitem [{\citenamefont {Niu}\ \emph {et~al.}(2023)\citenamefont {Niu},
  \citenamefont {Zhang}, \citenamefont {Liu}, \citenamefont {Qiu},
  \citenamefont {Huang}, \citenamefont {Huang}, \citenamefont {Jia},
  \citenamefont {Liu}, \citenamefont {Tao}, \citenamefont {Wei} \emph
  {et~al.}}]{Niu2023}%
  \BibitemOpen
  \bibfield  {author} {\bibinfo {author} {\bibfnamefont {J.}~\bibnamefont
  {Niu}}, \bibinfo {author} {\bibfnamefont {L.}~\bibnamefont {Zhang}}, \bibinfo
  {author} {\bibfnamefont {Y.}~\bibnamefont {Liu}}, \bibinfo {author}
  {\bibfnamefont {J.}~\bibnamefont {Qiu}}, \bibinfo {author} {\bibfnamefont
  {W.}~\bibnamefont {Huang}}, \bibinfo {author} {\bibfnamefont
  {J.}~\bibnamefont {Huang}}, \bibinfo {author} {\bibfnamefont
  {H.}~\bibnamefont {Jia}}, \bibinfo {author} {\bibfnamefont {J.}~\bibnamefont
  {Liu}}, \bibinfo {author} {\bibfnamefont {Z.}~\bibnamefont {Tao}}, \bibinfo
  {author} {\bibfnamefont {W.}~\bibnamefont {Wei}}, \emph {et~al.},\ }\bibfield
   {title} {\bibinfo {title} {Low-loss interconnects for modular
  superconducting quantum processors},\ }\href
  {https://doi.org/10.1038/s41928-023-00925-z} {\bibfield  {journal} {\bibinfo
  {journal} {Nat. Electron.}\ }\textbf {\bibinfo {volume} {6}},\ \bibinfo
  {pages} {235} (\bibinfo {year} {2023})}\BibitemShut {NoStop}%
\bibitem [{\citenamefont {Qiu}\ \emph {et~al.}(2025)\citenamefont {Qiu},
  \citenamefont {Liu}, \citenamefont {Hu}, \citenamefont {Wu}, \citenamefont
  {Niu}, \citenamefont {Zhang}, \citenamefont {Huang}, \citenamefont {Chen},
  \citenamefont {Li}, \citenamefont {Liu} \emph {et~al.}}]{Qiu2025}%
  \BibitemOpen
  \bibfield  {author} {\bibinfo {author} {\bibfnamefont {J.}~\bibnamefont
  {Qiu}}, \bibinfo {author} {\bibfnamefont {Y.}~\bibnamefont {Liu}}, \bibinfo
  {author} {\bibfnamefont {L.}~\bibnamefont {Hu}}, \bibinfo {author}
  {\bibfnamefont {Y.}~\bibnamefont {Wu}}, \bibinfo {author} {\bibfnamefont
  {J.}~\bibnamefont {Niu}}, \bibinfo {author} {\bibfnamefont {L.}~\bibnamefont
  {Zhang}}, \bibinfo {author} {\bibfnamefont {W.}~\bibnamefont {Huang}},
  \bibinfo {author} {\bibfnamefont {Y.}~\bibnamefont {Chen}}, \bibinfo {author}
  {\bibfnamefont {J.}~\bibnamefont {Li}}, \bibinfo {author} {\bibfnamefont
  {S.}~\bibnamefont {Liu}}, \emph {et~al.},\ }\bibfield  {title} {\bibinfo
  {title} {Deterministic quantum state and gate teleportation between distant
  superconducting chips},\ }\href {https://doi.org/10.1016/j.scib.2024.11.047}
  {\bibfield  {journal} {\bibinfo  {journal} {Sci. Bull.}\ }\textbf {\bibinfo
  {volume} {70}},\ \bibinfo {pages} {351} (\bibinfo {year} {2025})}\BibitemShut
  {NoStop}%
\bibitem [{\citenamefont {Song}\ \emph {et~al.}(2025)\citenamefont {Song},
  \citenamefont {Yang}, \citenamefont {Liu}, \citenamefont {Zhang},
  \citenamefont {Xue}, \citenamefont {Mi}, \citenamefont {Zhang}, \citenamefont
  {Yan}, \citenamefont {Jin},\ and\ \citenamefont {Yu}}]{Song2025}%
  \BibitemOpen
  \bibfield  {author} {\bibinfo {author} {\bibfnamefont {J.}~\bibnamefont
  {Song}}, \bibinfo {author} {\bibfnamefont {S.}~\bibnamefont {Yang}}, \bibinfo
  {author} {\bibfnamefont {P.}~\bibnamefont {Liu}}, \bibinfo {author}
  {\bibfnamefont {H.-L.}\ \bibnamefont {Zhang}}, \bibinfo {author}
  {\bibfnamefont {G.-M.}\ \bibnamefont {Xue}}, \bibinfo {author} {\bibfnamefont
  {Z.-Y.}\ \bibnamefont {Mi}}, \bibinfo {author} {\bibfnamefont {W.-G.}\
  \bibnamefont {Zhang}}, \bibinfo {author} {\bibfnamefont {F.}~\bibnamefont
  {Yan}}, \bibinfo {author} {\bibfnamefont {Y.-R.}\ \bibnamefont {Jin}},\ and\
  \bibinfo {author} {\bibfnamefont {H.-F.}\ \bibnamefont {Yu}},\ }\bibfield
  {title} {\bibinfo {title} {Realization of high-fidelity perfect entanglers
  between remote superconducting quantum processors},\ }\href
  {https://doi.org/10.1103/npr7-b7kq} {\bibfield  {journal} {\bibinfo
  {journal} {Phys. Rev. Lett.}\ }\textbf {\bibinfo {volume} {135}},\ \bibinfo
  {pages} {050603} (\bibinfo {year} {2025})}\BibitemShut {NoStop}%
\bibitem [{\citenamefont {Ramette}\ \emph {et~al.}(2024)\citenamefont
  {Ramette}, \citenamefont {Sinclair}, \citenamefont {Breuckmann},\ and\
  \citenamefont {Vuleti{\'c}}}]{Ramette2024}%
  \BibitemOpen
  \bibfield  {author} {\bibinfo {author} {\bibfnamefont {J.}~\bibnamefont
  {Ramette}}, \bibinfo {author} {\bibfnamefont {J.}~\bibnamefont {Sinclair}},
  \bibinfo {author} {\bibfnamefont {N.~P.}\ \bibnamefont {Breuckmann}},\ and\
  \bibinfo {author} {\bibfnamefont {V.}~\bibnamefont {Vuleti{\'c}}},\
  }\bibfield  {title} {\bibinfo {title} {Fault-tolerant connection of
  error-corrected qubits with noisy links},\ }\href
  {https://doi.org/10.1038/s41534-024-00855-4} {\bibfield  {journal} {\bibinfo
  {journal} {npj Quantum Inf.}\ }\textbf {\bibinfo {volume} {10}},\ \bibinfo
  {pages} {58} (\bibinfo {year} {2024})}\BibitemShut {NoStop}%
\bibitem [{\citenamefont {de~Bone}\ \emph {et~al.}(2024)\citenamefont
  {de~Bone}, \citenamefont {M{\"o}ller}, \citenamefont {Bradley}, \citenamefont
  {Taminiau},\ and\ \citenamefont {Elkouss}}]{deBone2024}%
  \BibitemOpen
  \bibfield  {author} {\bibinfo {author} {\bibfnamefont {S.}~\bibnamefont
  {de~Bone}}, \bibinfo {author} {\bibfnamefont {P.}~\bibnamefont {M{\"o}ller}},
  \bibinfo {author} {\bibfnamefont {C.~E.}\ \bibnamefont {Bradley}}, \bibinfo
  {author} {\bibfnamefont {T.~H.}\ \bibnamefont {Taminiau}},\ and\ \bibinfo
  {author} {\bibfnamefont {D.}~\bibnamefont {Elkouss}},\ }\bibfield  {title}
  {\bibinfo {title} {Thresholds for the distributed surface code in the
  presence of memory decoherence},\ }\href {https://doi.org/10.1116/5.0200190}
  {\bibfield  {journal} {\bibinfo  {journal} {AVS Quantum Sci.}\ }\textbf
  {\bibinfo {volume} {6}},\ \bibinfo {pages} {033801} (\bibinfo {year}
  {2024})}\BibitemShut {NoStop}%
\bibitem [{\citenamefont {Singh}\ \emph
  {et~al.}(2026{\natexlab{a}})\citenamefont {Singh}, \citenamefont {Gu},
  \citenamefont {de~Bone}, \citenamefont {Villase{\~n}or}, \citenamefont
  {Elkouss},\ and\ \citenamefont {Borregaard}}]{Singh2026}%
  \BibitemOpen
  \bibfield  {author} {\bibinfo {author} {\bibfnamefont {S.}~\bibnamefont
  {Singh}}, \bibinfo {author} {\bibfnamefont {F.}~\bibnamefont {Gu}}, \bibinfo
  {author} {\bibfnamefont {S.}~\bibnamefont {de~Bone}}, \bibinfo {author}
  {\bibfnamefont {E.}~\bibnamefont {Villase{\~n}or}}, \bibinfo {author}
  {\bibfnamefont {D.}~\bibnamefont {Elkouss}},\ and\ \bibinfo {author}
  {\bibfnamefont {J.}~\bibnamefont {Borregaard}},\ }\bibfield  {title}
  {\bibinfo {title} {Modular architectures and entanglement schemes for
  error-corrected distributed quantum computation},\ }\href
  {https://doi.org/10.1038/s41534-025-01146-2} {\bibfield  {journal} {\bibinfo
  {journal} {npj Quantum Inf.}\ }\textbf {\bibinfo {volume} {12}},\ \bibinfo
  {pages} {3} (\bibinfo {year} {2026}{\natexlab{a}})}\BibitemShut {NoStop}%
\bibitem [{\citenamefont {Yu}\ and\ \citenamefont {Liu}(2026)}]{YuLiu2026}%
  \BibitemOpen
  \bibfield  {author} {\bibinfo {author} {\bibfnamefont {Q.}~\bibnamefont
  {Yu}}\ and\ \bibinfo {author} {\bibfnamefont {K.}~\bibnamefont {Liu}},\
  }\href@noop {} {\bibinfo {title} {Taming spacetime overhead and design
  complexity in distributed fault-tolerant superconducting quantum
  computation}} (\bibinfo {year} {2026}),\ \Eprint
  {https://arxiv.org/abs/2608.23159} {arXiv:2608.23159 [quant-ph]} \BibitemShut
  {NoStop}%
\bibitem [{\citenamefont {Ghosh}\ \emph {et~al.}(2013)\citenamefont {Ghosh},
  \citenamefont {Fowler}, \citenamefont {Martinis},\ and\ \citenamefont
  {Geller}}]{Ghosh2013}%
  \BibitemOpen
  \bibfield  {author} {\bibinfo {author} {\bibfnamefont {J.}~\bibnamefont
  {Ghosh}}, \bibinfo {author} {\bibfnamefont {A.~G.}\ \bibnamefont {Fowler}},
  \bibinfo {author} {\bibfnamefont {J.~M.}\ \bibnamefont {Martinis}},\ and\
  \bibinfo {author} {\bibfnamefont {M.~R.}\ \bibnamefont {Geller}},\ }\bibfield
   {title} {\bibinfo {title} {Understanding the effects of leakage in
  superconducting quantum-error-detection circuits},\ }\href
  {https://doi.org/10.1103/PhysRevA.88.062329} {\bibfield  {journal} {\bibinfo
  {journal} {Phys. Rev. A}\ }\textbf {\bibinfo {volume} {88}},\ \bibinfo
  {pages} {062329} (\bibinfo {year} {2013})}\BibitemShut {NoStop}%
\bibitem [{\citenamefont {Fowler}(2013)}]{FowlerLeakage2013}%
  \BibitemOpen
  \bibfield  {author} {\bibinfo {author} {\bibfnamefont {A.~G.}\ \bibnamefont
  {Fowler}},\ }\bibfield  {title} {\bibinfo {title} {Coping with qubit leakage
  in topological codes},\ }\href {https://doi.org/10.1103/PhysRevA.88.042308}
  {\bibfield  {journal} {\bibinfo  {journal} {Phys. Rev. A}\ }\textbf {\bibinfo
  {volume} {88}},\ \bibinfo {pages} {042308} (\bibinfo {year}
  {2013})}\BibitemShut {NoStop}%
\bibitem [{\citenamefont {McEwen}\ \emph {et~al.}(2021)\citenamefont {McEwen},
  \citenamefont {Kafri}, \citenamefont {Chen}, \citenamefont {Atalaya},
  \citenamefont {Satzinger}, \citenamefont {Quintana}, \citenamefont {Klimov},
  \citenamefont {Sank}, \citenamefont {Gidney}, \citenamefont {Fowler} \emph
  {et~al.}}]{McEwen2021}%
  \BibitemOpen
  \bibfield  {author} {\bibinfo {author} {\bibfnamefont {M.}~\bibnamefont
  {McEwen}}, \bibinfo {author} {\bibfnamefont {D.}~\bibnamefont {Kafri}},
  \bibinfo {author} {\bibfnamefont {Z.}~\bibnamefont {Chen}}, \bibinfo {author}
  {\bibfnamefont {J.}~\bibnamefont {Atalaya}}, \bibinfo {author} {\bibfnamefont
  {K.~J.}\ \bibnamefont {Satzinger}}, \bibinfo {author} {\bibfnamefont
  {C.}~\bibnamefont {Quintana}}, \bibinfo {author} {\bibfnamefont {P.~V.}\
  \bibnamefont {Klimov}}, \bibinfo {author} {\bibfnamefont {D.}~\bibnamefont
  {Sank}}, \bibinfo {author} {\bibfnamefont {C.}~\bibnamefont {Gidney}},
  \bibinfo {author} {\bibfnamefont {A.~G.}\ \bibnamefont {Fowler}}, \emph
  {et~al.},\ }\bibfield  {title} {\bibinfo {title} {Removing leakage-induced
  correlated errors in superconducting quantum error correction},\ }\href
  {https://doi.org/10.1038/s41467-021-21982-y} {\bibfield  {journal} {\bibinfo
  {journal} {Nat. Commun.}\ }\textbf {\bibinfo {volume} {12}},\ \bibinfo
  {pages} {1761} (\bibinfo {year} {2021})}\BibitemShut {NoStop}%
\bibitem [{\citenamefont {Miao}\ \emph {et~al.}(2023)\citenamefont {Miao},
  \citenamefont {McEwen}, \citenamefont {Atalaya}, \citenamefont {Kafri},
  \citenamefont {Pryadko}, \citenamefont {Bengtsson}, \citenamefont {Opremcak},
  \citenamefont {Satzinger}, \citenamefont {Chen}, \citenamefont {Klimov} \emph
  {et~al.}}]{Miao2023}%
  \BibitemOpen
  \bibfield  {author} {\bibinfo {author} {\bibfnamefont {K.~C.}\ \bibnamefont
  {Miao}}, \bibinfo {author} {\bibfnamefont {M.}~\bibnamefont {McEwen}},
  \bibinfo {author} {\bibfnamefont {J.}~\bibnamefont {Atalaya}}, \bibinfo
  {author} {\bibfnamefont {D.}~\bibnamefont {Kafri}}, \bibinfo {author}
  {\bibfnamefont {L.~P.}\ \bibnamefont {Pryadko}}, \bibinfo {author}
  {\bibfnamefont {A.}~\bibnamefont {Bengtsson}}, \bibinfo {author}
  {\bibfnamefont {A.}~\bibnamefont {Opremcak}}, \bibinfo {author}
  {\bibfnamefont {K.~J.}\ \bibnamefont {Satzinger}}, \bibinfo {author}
  {\bibfnamefont {Z.}~\bibnamefont {Chen}}, \bibinfo {author} {\bibfnamefont
  {P.~V.}\ \bibnamefont {Klimov}}, \emph {et~al.},\ }\bibfield  {title}
  {\bibinfo {title} {Overcoming leakage in quantum error correction},\ }\href
  {https://doi.org/10.1038/s41567-023-02226-w} {\bibfield  {journal} {\bibinfo
  {journal} {Nat. Phys.}\ }\textbf {\bibinfo {volume} {19}},\ \bibinfo {pages}
  {1780} (\bibinfo {year} {2023})}\BibitemShut {NoStop}%
\bibitem [{\citenamefont {Suchara}\ \emph {et~al.}(2015)\citenamefont
  {Suchara}, \citenamefont {Cross},\ and\ \citenamefont
  {Gambetta}}]{Suchara2015}%
  \BibitemOpen
  \bibfield  {author} {\bibinfo {author} {\bibfnamefont {M.}~\bibnamefont
  {Suchara}}, \bibinfo {author} {\bibfnamefont {A.~W.}\ \bibnamefont {Cross}},\
  and\ \bibinfo {author} {\bibfnamefont {J.~M.}\ \bibnamefont {Gambetta}},\
  }\bibfield  {title} {\bibinfo {title} {Leakage suppression in the toric
  code},\ }\href {https://doi.org/10.26421/QIC15.11-12-8} {\bibfield  {journal}
  {\bibinfo  {journal} {Quantum Inf. Comput.}\ }\textbf {\bibinfo {volume}
  {15}},\ \bibinfo {pages} {997} (\bibinfo {year} {2015})}\BibitemShut
  {NoStop}%
\bibitem [{\citenamefont {Ziad}\ \emph {et~al.}(2025)\citenamefont {Ziad},
  \citenamefont {Zalawadiya}, \citenamefont {Topal}, \citenamefont {Camps},
  \citenamefont {Geh{\'{e}}r}, \citenamefont {Stafford},\ and\ \citenamefont
  {Turner}}]{LocalClustering2025}%
  \BibitemOpen
  \bibfield  {author} {\bibinfo {author} {\bibfnamefont {A.~B.}\ \bibnamefont
  {Ziad}}, \bibinfo {author} {\bibfnamefont {A.}~\bibnamefont {Zalawadiya}},
  \bibinfo {author} {\bibfnamefont {C.}~\bibnamefont {Topal}}, \bibinfo
  {author} {\bibfnamefont {J.}~\bibnamefont {Camps}}, \bibinfo {author}
  {\bibfnamefont {G.~P.}\ \bibnamefont {Geh{\'{e}}r}}, \bibinfo {author}
  {\bibfnamefont {M.~P.}\ \bibnamefont {Stafford}},\ and\ \bibinfo {author}
  {\bibfnamefont {M.~L.}\ \bibnamefont {Turner}},\ }\bibfield  {title}
  {\bibinfo {title} {Local clustering decoder as a fast and adaptive hardware
  decoder for the surface code},\ }\href
  {https://doi.org/10.1038/s41467-025-66773-x} {\bibfield  {journal} {\bibinfo
  {journal} {Nat. Commun.}\ }\textbf {\bibinfo {volume} {16}},\ \bibinfo
  {pages} {11048} (\bibinfo {year} {2025})}\BibitemShut {NoStop}%
\bibitem [{\citenamefont {Kitaev}(2003)}]{Kitaev2003}%
  \BibitemOpen
  \bibfield  {author} {\bibinfo {author} {\bibfnamefont {A.~Y.}\ \bibnamefont
  {Kitaev}},\ }\bibfield  {title} {\bibinfo {title} {Fault-tolerant quantum
  computation by anyons},\ }\href
  {https://doi.org/10.1016/S0003-4916(02)00018-0} {\bibfield  {journal}
  {\bibinfo  {journal} {Ann. Phys.}\ }\textbf {\bibinfo {volume} {303}},\
  \bibinfo {pages} {2} (\bibinfo {year} {2003})}\BibitemShut {NoStop}%
\bibitem [{\citenamefont {Wu}\ \emph {et~al.}(2022)\citenamefont {Wu},
  \citenamefont {Li}, \citenamefont {Zhang}, \citenamefont {Guerreschi},
  \citenamefont {Ding},\ and\ \citenamefont {Xie}}]{Wu2022}%
  \BibitemOpen
  \bibfield  {author} {\bibinfo {author} {\bibfnamefont {A.}~\bibnamefont
  {Wu}}, \bibinfo {author} {\bibfnamefont {G.}~\bibnamefont {Li}}, \bibinfo
  {author} {\bibfnamefont {H.}~\bibnamefont {Zhang}}, \bibinfo {author}
  {\bibfnamefont {G.~G.}\ \bibnamefont {Guerreschi}}, \bibinfo {author}
  {\bibfnamefont {Y.}~\bibnamefont {Ding}},\ and\ \bibinfo {author}
  {\bibfnamefont {Y.}~\bibnamefont {Xie}},\ }\bibfield  {title} {\bibinfo
  {title} {A synthesis framework for stitching surface code with
  superconducting quantum devices},\ }in\ \href
  {https://doi.org/10.1145/3470496.3527381} {\emph {\bibinfo {booktitle}
  {Proceedings of the 49th Annual International Symposium on Computer
  Architecture}}}\ (\bibinfo  {publisher} {Association for Computing
  Machinery},\ \bibinfo {address} {New York, NY},\ \bibinfo {year} {2022})\
  pp.\ \bibinfo {pages} {337--350}\BibitemShut {NoStop}%
\bibitem [{\citenamefont {Lin}\ \emph {et~al.}(2024)\citenamefont {Lin},
  \citenamefont {Viszlai}, \citenamefont {Smith}, \citenamefont {Ravi},
  \citenamefont {Yuan}, \citenamefont {Chong},\ and\ \citenamefont
  {Brown}}]{Lin2024}%
  \BibitemOpen
  \bibfield  {author} {\bibinfo {author} {\bibfnamefont {S.~F.}\ \bibnamefont
  {Lin}}, \bibinfo {author} {\bibfnamefont {J.}~\bibnamefont {Viszlai}},
  \bibinfo {author} {\bibfnamefont {K.~N.}\ \bibnamefont {Smith}}, \bibinfo
  {author} {\bibfnamefont {G.~S.}\ \bibnamefont {Ravi}}, \bibinfo {author}
  {\bibfnamefont {C.}~\bibnamefont {Yuan}}, \bibinfo {author} {\bibfnamefont
  {F.~T.}\ \bibnamefont {Chong}},\ and\ \bibinfo {author} {\bibfnamefont
  {B.~J.}\ \bibnamefont {Brown}},\ }\bibfield  {title} {\bibinfo {title}
  {Codesign of quantum error-correcting codes and modular chiplets in the
  presence of defects},\ }in\ \href {https://doi.org/10.1145/3620665.3640362}
  {\emph {\bibinfo {booktitle} {Proceedings of the 29th ACM International
  Conference on Architectural Support for Programming Languages and Operating
  Systems}}},\ Vol.~\bibinfo {volume} {2}\ (\bibinfo  {publisher} {Association
  for Computing Machinery},\ \bibinfo {address} {New York, NY},\ \bibinfo
  {year} {2024})\ pp.\ \bibinfo {pages} {216--231}\BibitemShut {NoStop}%
\bibitem [{\citenamefont {Horsman}\ \emph {et~al.}(2012)\citenamefont
  {Horsman}, \citenamefont {Fowler}, \citenamefont {Devitt},\ and\
  \citenamefont {Van~Meter}}]{Horsman2012}%
  \BibitemOpen
  \bibfield  {author} {\bibinfo {author} {\bibfnamefont {D.}~\bibnamefont
  {Horsman}}, \bibinfo {author} {\bibfnamefont {A.~G.}\ \bibnamefont {Fowler}},
  \bibinfo {author} {\bibfnamefont {S.}~\bibnamefont {Devitt}},\ and\ \bibinfo
  {author} {\bibfnamefont {R.}~\bibnamefont {Van~Meter}},\ }\bibfield  {title}
  {\bibinfo {title} {Surface code quantum computing by lattice surgery},\
  }\href {https://doi.org/10.1088/1367-2630/14/12/123011} {\bibfield  {journal}
  {\bibinfo  {journal} {New J. Phys.}\ }\textbf {\bibinfo {volume} {14}},\
  \bibinfo {pages} {123011} (\bibinfo {year} {2012})}\BibitemShut {NoStop}%
\bibitem [{\citenamefont {Tomita}\ and\ \citenamefont
  {Svore}(2014)}]{TomitaSvore2014}%
  \BibitemOpen
  \bibfield  {author} {\bibinfo {author} {\bibfnamefont {Y.}~\bibnamefont
  {Tomita}}\ and\ \bibinfo {author} {\bibfnamefont {K.~M.}\ \bibnamefont
  {Svore}},\ }\bibfield  {title} {\bibinfo {title} {Low-distance surface codes
  under realistic quantum noise},\ }\href
  {https://doi.org/10.1103/PhysRevA.90.062320} {\bibfield  {journal} {\bibinfo
  {journal} {Phys. Rev. A}\ }\textbf {\bibinfo {volume} {90}},\ \bibinfo
  {pages} {062320} (\bibinfo {year} {2014})}\BibitemShut {NoStop}%
\bibitem [{\citenamefont {Higgott}\ \emph {et~al.}(2023)\citenamefont
  {Higgott}, \citenamefont {Bohdanowicz}, \citenamefont {Kubica}, \citenamefont
  {Flammia},\ and\ \citenamefont {Campbell}}]{Higgott2023}%
  \BibitemOpen
  \bibfield  {author} {\bibinfo {author} {\bibfnamefont {O.}~\bibnamefont
  {Higgott}}, \bibinfo {author} {\bibfnamefont {T.~C.}\ \bibnamefont
  {Bohdanowicz}}, \bibinfo {author} {\bibfnamefont {A.}~\bibnamefont {Kubica}},
  \bibinfo {author} {\bibfnamefont {S.~T.}\ \bibnamefont {Flammia}},\ and\
  \bibinfo {author} {\bibfnamefont {E.~T.}\ \bibnamefont {Campbell}},\
  }\bibfield  {title} {\bibinfo {title} {Improved decoding of circuit noise and
  fragile boundaries of tailored surface codes},\ }\href
  {https://doi.org/10.1103/PhysRevX.13.031007} {\bibfield  {journal} {\bibinfo
  {journal} {Phys. Rev. X}\ }\textbf {\bibinfo {volume} {13}},\ \bibinfo
  {pages} {031007} (\bibinfo {year} {2023})}\BibitemShut {NoStop}%
\bibitem [{\citenamefont {Bausch}\ \emph {et~al.}(2024)\citenamefont {Bausch},
  \citenamefont {Senior}, \citenamefont {Heras}, \citenamefont {Edlich},
  \citenamefont {Davies}, \citenamefont {Newman}, \citenamefont {Jones},
  \citenamefont {Satzinger}, \citenamefont {Niu}, \citenamefont {Blackwell}
  \emph {et~al.}}]{Bausch2024}%
  \BibitemOpen
  \bibfield  {author} {\bibinfo {author} {\bibfnamefont {J.}~\bibnamefont
  {Bausch}}, \bibinfo {author} {\bibfnamefont {A.~W.}\ \bibnamefont {Senior}},
  \bibinfo {author} {\bibfnamefont {F.~J.~H.}\ \bibnamefont {Heras}}, \bibinfo
  {author} {\bibfnamefont {T.}~\bibnamefont {Edlich}}, \bibinfo {author}
  {\bibfnamefont {A.}~\bibnamefont {Davies}}, \bibinfo {author} {\bibfnamefont
  {M.}~\bibnamefont {Newman}}, \bibinfo {author} {\bibfnamefont
  {C.}~\bibnamefont {Jones}}, \bibinfo {author} {\bibfnamefont
  {K.}~\bibnamefont {Satzinger}}, \bibinfo {author} {\bibfnamefont {M.~Y.}\
  \bibnamefont {Niu}}, \bibinfo {author} {\bibfnamefont {S.}~\bibnamefont
  {Blackwell}}, \emph {et~al.},\ }\bibfield  {title} {\bibinfo {title}
  {Learning high-accuracy error decoding for quantum processors},\ }\href
  {https://doi.org/10.1038/s41586-024-08148-8} {\bibfield  {journal} {\bibinfo
  {journal} {Nature}\ }\textbf {\bibinfo {volume} {635}},\ \bibinfo {pages}
  {834} (\bibinfo {year} {2024})}\BibitemShut {NoStop}%
\bibitem [{\citenamefont {Jacinto}\ \emph {et~al.}(2026)\citenamefont
  {Jacinto}, \citenamefont {Gouzien},\ and\ \citenamefont
  {Sangouard}}]{Jacinto2026}%
  \BibitemOpen
  \bibfield  {author} {\bibinfo {author} {\bibfnamefont {H.}~\bibnamefont
  {Jacinto}}, \bibinfo {author} {\bibfnamefont {{\'E}.}~\bibnamefont
  {Gouzien}},\ and\ \bibinfo {author} {\bibfnamefont {N.}~\bibnamefont
  {Sangouard}},\ }\bibfield  {title} {\bibinfo {title} {Network requirements
  for distributed quantum computation},\ }\href
  {https://doi.org/10.1103/v9ln-c4v2} {\bibfield  {journal} {\bibinfo
  {journal} {Phys. Rev. Research}\ }\textbf {\bibinfo {volume} {8}},\ \bibinfo
  {pages} {013205} (\bibinfo {year} {2026})}\BibitemShut {NoStop}%
\bibitem [{\citenamefont {Marqversen}\ \emph {et~al.}(2026)\citenamefont
  {Marqversen}, \citenamefont {Baranes}, \citenamefont {Sirotin},\ and\
  \citenamefont {Borregaard}}]{Marqversen2026}%
  \BibitemOpen
  \bibfield  {author} {\bibinfo {author} {\bibfnamefont {F.~K.}\ \bibnamefont
  {Marqversen}}, \bibinfo {author} {\bibfnamefont {G.}~\bibnamefont {Baranes}},
  \bibinfo {author} {\bibfnamefont {M.}~\bibnamefont {Sirotin}},\ and\ \bibinfo
  {author} {\bibfnamefont {J.}~\bibnamefont {Borregaard}},\ }\bibfield  {title}
  {\bibinfo {title} {Fault-tolerant interfaces for modular quantum computing on
  diverse qubit platforms},\ }\href {https://doi.org/10.1103/ds45-fm9n}
  {\bibfield  {journal} {\bibinfo  {journal} {Phys. Rev. Research}\ }\textbf
  {\bibinfo {volume} {8}},\ \bibinfo {pages} {023097} (\bibinfo {year}
  {2026})}\BibitemShut {NoStop}%
\bibitem [{\citenamefont {Singh}\ \emph
  {et~al.}(2026{\natexlab{b}})\citenamefont {Singh}, \citenamefont {Kashiwagi},
  \citenamefont {Tanji}, \citenamefont {Roga}, \citenamefont {Bhatti},
  \citenamefont {Takeoka},\ and\ \citenamefont {Elkouss}}]{SingleShotGHZ2026}%
  \BibitemOpen
  \bibfield  {author} {\bibinfo {author} {\bibfnamefont {S.}~\bibnamefont
  {Singh}}, \bibinfo {author} {\bibfnamefont {R.}~\bibnamefont {Kashiwagi}},
  \bibinfo {author} {\bibfnamefont {K.}~\bibnamefont {Tanji}}, \bibinfo
  {author} {\bibfnamefont {W.}~\bibnamefont {Roga}}, \bibinfo {author}
  {\bibfnamefont {D.}~\bibnamefont {Bhatti}}, \bibinfo {author} {\bibfnamefont
  {M.}~\bibnamefont {Takeoka}},\ and\ \bibinfo {author} {\bibfnamefont
  {D.}~\bibnamefont {Elkouss}},\ }\bibfield  {title} {\bibinfo {title}
  {Fault-tolerant modular quantum computing with surface codes using
  single-shot emission-based hardware},\ }\href
  {https://doi.org/10.1103/6mqy-sd3d} {\bibfield  {journal} {\bibinfo
  {journal} {Phys. Rev. Applied}\ }\textbf {\bibinfo {volume} {26}},\ \bibinfo
  {pages} {024005} (\bibinfo {year} {2026}{\natexlab{b}})}\BibitemShut
  {NoStop}%
\bibitem [{\citenamefont {Ma}(2026)}]{Ma2026Data}%
  \BibitemOpen
  \bibfield  {author} {\bibinfo {author} {\bibfnamefont {X.}~\bibnamefont
  {Ma}},\ }\bibfield  {title} {\bibinfo {title} {{Scaling and Performance
  Limits of Distributed Surface Codes with Sparse Interconnects and Explicit
  Leakage}},\ }\href {https://doi.org/10.5281/zenodo.25372507}
  {10.5281/zenodo.25372507} (\bibinfo {year} {2026}),\ \bibinfo {note}
  {{Zenodo, version 0.3 [Dataset]}}\BibitemShut {NoStop}%
\bibitem [{\citenamefont {Wood}\ and\ \citenamefont
  {Gambetta}(2018)}]{Wood2018}%
  \BibitemOpen
  \bibfield  {author} {\bibinfo {author} {\bibfnamefont {C.~J.}\ \bibnamefont
  {Wood}}\ and\ \bibinfo {author} {\bibfnamefont {J.~M.}\ \bibnamefont
  {Gambetta}},\ }\bibfield  {title} {\bibinfo {title} {Quantification and
  characterization of leakage errors},\ }\href
  {https://doi.org/10.1103/PhysRevA.97.032306} {\bibfield  {journal} {\bibinfo
  {journal} {Phys. Rev. A}\ }\textbf {\bibinfo {volume} {97}},\ \bibinfo
  {pages} {032306} (\bibinfo {year} {2018})}\BibitemShut {NoStop}%
\bibitem [{\citenamefont {Marshall}\ and\ \citenamefont
  {Kafri}(2025)}]{MarshallKafri2025}%
  \BibitemOpen
  \bibfield  {author} {\bibinfo {author} {\bibfnamefont {J.}~\bibnamefont
  {Marshall}}\ and\ \bibinfo {author} {\bibfnamefont {D.}~\bibnamefont
  {Kafri}},\ }\bibfield  {title} {\bibinfo {title} {Incoherent approximation of
  leakage in quantum error correction},\ }\href
  {https://doi.org/10.1103/PhysRevApplied.23.054025} {\bibfield  {journal}
  {\bibinfo  {journal} {Phys. Rev. Applied}\ }\textbf {\bibinfo {volume}
  {23}},\ \bibinfo {pages} {054025} (\bibinfo {year} {2025})}\BibitemShut
  {NoStop}%
\bibitem [{\citenamefont {Aaronson}\ and\ \citenamefont
  {Gottesman}(2004)}]{AaronsonGottesman2004}%
  \BibitemOpen
  \bibfield  {author} {\bibinfo {author} {\bibfnamefont {S.}~\bibnamefont
  {Aaronson}}\ and\ \bibinfo {author} {\bibfnamefont {D.}~\bibnamefont
  {Gottesman}},\ }\bibfield  {title} {\bibinfo {title} {Improved simulation of
  stabilizer circuits},\ }\href {https://doi.org/10.1103/PhysRevA.70.052328}
  {\bibfield  {journal} {\bibinfo  {journal} {Phys. Rev. A}\ }\textbf {\bibinfo
  {volume} {70}},\ \bibinfo {pages} {052328} (\bibinfo {year}
  {2004})}\BibitemShut {NoStop}%
\bibitem [{\citenamefont {Battistel}\ \emph {et~al.}(2021)\citenamefont
  {Battistel}, \citenamefont {Varbanov},\ and\ \citenamefont
  {Terhal}}]{Battistel2021}%
  \BibitemOpen
  \bibfield  {author} {\bibinfo {author} {\bibfnamefont {F.}~\bibnamefont
  {Battistel}}, \bibinfo {author} {\bibfnamefont {B.~M.}\ \bibnamefont
  {Varbanov}},\ and\ \bibinfo {author} {\bibfnamefont {B.~M.}\ \bibnamefont
  {Terhal}},\ }\bibfield  {title} {\bibinfo {title} {Hardware-efficient
  leakage-reduction scheme for quantum error correction with superconducting
  transmon qubits},\ }\href {https://doi.org/10.1103/PRXQuantum.2.030314}
  {\bibfield  {journal} {\bibinfo  {journal} {PRX Quantum}\ }\textbf {\bibinfo
  {volume} {2}},\ \bibinfo {pages} {030314} (\bibinfo {year}
  {2021})}\BibitemShut {NoStop}%
\bibitem [{\citenamefont {Marques}\ \emph {et~al.}(2023)\citenamefont
  {Marques}, \citenamefont {Ali}, \citenamefont {Varbanov}, \citenamefont
  {Finkel}, \citenamefont {Veen}, \citenamefont {van~der Meer}, \citenamefont
  {Valles-Sanclemente}, \citenamefont {Muthusubramanian}, \citenamefont
  {Beekman}, \citenamefont {Haider} \emph {et~al.}}]{MicrowaveLRU2023}%
  \BibitemOpen
  \bibfield  {author} {\bibinfo {author} {\bibfnamefont {J.~F.}\ \bibnamefont
  {Marques}}, \bibinfo {author} {\bibfnamefont {H.}~\bibnamefont {Ali}},
  \bibinfo {author} {\bibfnamefont {B.~M.}\ \bibnamefont {Varbanov}}, \bibinfo
  {author} {\bibfnamefont {M.}~\bibnamefont {Finkel}}, \bibinfo {author}
  {\bibfnamefont {H.~M.}\ \bibnamefont {Veen}}, \bibinfo {author}
  {\bibfnamefont {S.~L.~M.}\ \bibnamefont {van~der Meer}}, \bibinfo {author}
  {\bibfnamefont {S.}~\bibnamefont {Valles-Sanclemente}}, \bibinfo {author}
  {\bibfnamefont {N.}~\bibnamefont {Muthusubramanian}}, \bibinfo {author}
  {\bibfnamefont {M.}~\bibnamefont {Beekman}}, \bibinfo {author} {\bibfnamefont
  {N.}~\bibnamefont {Haider}}, \emph {et~al.},\ }\bibfield  {title} {\bibinfo
  {title} {All-microwave leakage reduction units for quantum error correction
  with superconducting transmon qubits},\ }\href
  {https://doi.org/10.1103/PhysRevLett.130.250602} {\bibfield  {journal}
  {\bibinfo  {journal} {Phys. Rev. Lett.}\ }\textbf {\bibinfo {volume} {130}},\
  \bibinfo {pages} {250602} (\bibinfo {year} {2023})}\BibitemShut {NoStop}%
\bibitem [{\citenamefont {Xin}\ \emph {et~al.}(2026)\citenamefont {Xin},
  \citenamefont {van~der Meer}, \citenamefont {Serra-Peralta}, \citenamefont
  {Vroomans}, \citenamefont {Finkel}, \citenamefont {Veen}, \citenamefont
  {Beekman},\ and\ \citenamefont {DiCarlo}}]{ReadoutLRU2026}%
  \BibitemOpen
  \bibfield  {author} {\bibinfo {author} {\bibfnamefont {Y.}~\bibnamefont
  {Xin}}, \bibinfo {author} {\bibfnamefont {S.~L.~M.}\ \bibnamefont {van~der
  Meer}}, \bibinfo {author} {\bibfnamefont {M.}~\bibnamefont {Serra-Peralta}},
  \bibinfo {author} {\bibfnamefont {T.~H.~F.}\ \bibnamefont {Vroomans}},
  \bibinfo {author} {\bibfnamefont {M.}~\bibnamefont {Finkel}}, \bibinfo
  {author} {\bibfnamefont {H.~M.}\ \bibnamefont {Veen}}, \bibinfo {author}
  {\bibfnamefont {M.~W.}\ \bibnamefont {Beekman}},\ and\ \bibinfo {author}
  {\bibfnamefont {L.}~\bibnamefont {DiCarlo}},\ }\bibfield  {title} {\bibinfo
  {title} {Improved error correction with leakage reduction units built into
  qubit measurement in a superconducting quantum processor},\ }\href
  {https://doi.org/10.1103/y66v-988s} {\bibfield  {journal} {\bibinfo
  {journal} {PRX Quantum}\ }\textbf {\bibinfo {volume} {7}},\ \bibinfo {pages}
  {033062} (\bibinfo {year} {2026})}\BibitemShut {NoStop}%
\bibitem [{\citenamefont {Gidney}(2021)}]{Gidney2021}%
  \BibitemOpen
  \bibfield  {author} {\bibinfo {author} {\bibfnamefont {C.}~\bibnamefont
  {Gidney}},\ }\bibfield  {title} {\bibinfo {title} {{Stim}: a fast stabilizer
  circuit simulator},\ }\href {https://doi.org/10.22331/q-2021-07-06-497}
  {\bibfield  {journal} {\bibinfo  {journal} {Quantum}\ }\textbf {\bibinfo
  {volume} {5}},\ \bibinfo {pages} {497} (\bibinfo {year} {2021})}\BibitemShut
  {NoStop}%
\bibitem [{\citenamefont {Higgott}\ and\ \citenamefont
  {Gidney}(2025)}]{Higgott2025}%
  \BibitemOpen
  \bibfield  {author} {\bibinfo {author} {\bibfnamefont {O.}~\bibnamefont
  {Higgott}}\ and\ \bibinfo {author} {\bibfnamefont {C.}~\bibnamefont
  {Gidney}},\ }\bibfield  {title} {\bibinfo {title} {{Sparse Blossom}:
  correcting a million errors per core second with minimum-weight matching},\
  }\href {https://doi.org/10.22331/q-2025-01-20-1600} {\bibfield  {journal}
  {\bibinfo  {journal} {Quantum}\ }\textbf {\bibinfo {volume} {9}},\ \bibinfo
  {pages} {1600} (\bibinfo {year} {2025})}\BibitemShut {NoStop}%
\bibitem [{\citenamefont {O'Brien}\ \emph {et~al.}(2017)\citenamefont
  {O'Brien}, \citenamefont {Tarasinski},\ and\ \citenamefont
  {DiCarlo}}]{OBrien2017}%
  \BibitemOpen
  \bibfield  {author} {\bibinfo {author} {\bibfnamefont {T.~E.}\ \bibnamefont
  {O'Brien}}, \bibinfo {author} {\bibfnamefont {B.}~\bibnamefont
  {Tarasinski}},\ and\ \bibinfo {author} {\bibfnamefont {L.}~\bibnamefont
  {DiCarlo}},\ }\bibfield  {title} {\bibinfo {title} {Density-matrix simulation
  of small surface codes under current and projected experimental noise},\
  }\href {https://doi.org/10.1038/s41534-017-0039-x} {\bibfield  {journal}
  {\bibinfo  {journal} {npj Quantum Inf.}\ }\textbf {\bibinfo {volume} {3}},\
  \bibinfo {pages} {39} (\bibinfo {year} {2017})}\BibitemShut {NoStop}%
\bibitem [{\citenamefont {Brown}\ \emph {et~al.}(2019)\citenamefont {Brown},
  \citenamefont {Newman},\ and\ \citenamefont {Brown}}]{BrownLeakage2019}%
  \BibitemOpen
  \bibfield  {author} {\bibinfo {author} {\bibfnamefont {N.~C.}\ \bibnamefont
  {Brown}}, \bibinfo {author} {\bibfnamefont {M.}~\bibnamefont {Newman}},\ and\
  \bibinfo {author} {\bibfnamefont {K.~R.}\ \bibnamefont {Brown}},\ }\bibfield
  {title} {\bibinfo {title} {Handling leakage with subsystem codes},\ }\href
  {https://doi.org/10.1088/1367-2630/ab3372} {\bibfield  {journal} {\bibinfo
  {journal} {New J. Phys.}\ }\textbf {\bibinfo {volume} {21}},\ \bibinfo
  {pages} {073055} (\bibinfo {year} {2019})}\BibitemShut {NoStop}%
\bibitem [{\citenamefont {Varbanov}\ \emph {et~al.}(2020)\citenamefont
  {Varbanov}, \citenamefont {Battistel}, \citenamefont {Tarasinski},
  \citenamefont {Ostroukh}, \citenamefont {O'Brien}, \citenamefont {DiCarlo},\
  and\ \citenamefont {Terhal}}]{Varbanov2020}%
  \BibitemOpen
  \bibfield  {author} {\bibinfo {author} {\bibfnamefont {B.~M.}\ \bibnamefont
  {Varbanov}}, \bibinfo {author} {\bibfnamefont {F.}~\bibnamefont {Battistel}},
  \bibinfo {author} {\bibfnamefont {B.~M.}\ \bibnamefont {Tarasinski}},
  \bibinfo {author} {\bibfnamefont {V.~P.}\ \bibnamefont {Ostroukh}}, \bibinfo
  {author} {\bibfnamefont {T.~E.}\ \bibnamefont {O'Brien}}, \bibinfo {author}
  {\bibfnamefont {L.}~\bibnamefont {DiCarlo}},\ and\ \bibinfo {author}
  {\bibfnamefont {B.~M.}\ \bibnamefont {Terhal}},\ }\bibfield  {title}
  {\bibinfo {title} {Leakage detection for a transmon-based surface code},\
  }\href {https://doi.org/10.1038/s41534-020-00330-w} {\bibfield  {journal}
  {\bibinfo  {journal} {npj Quantum Inf.}\ }\textbf {\bibinfo {volume} {6}},\
  \bibinfo {pages} {102} (\bibinfo {year} {2020})}\BibitemShut {NoStop}%
\end{thebibliography}%
\end{document}